\documentclass[11pt,a4paper]{article}
\usepackage[left=24mm,right=24mm,top=22mm,bottom=23mm,footskip=18pt]{geometry}
\usepackage[T1]{fontenc}
\usepackage{amsmath,amssymb,array,graphicx,flafter,placeins,xcolor}
\usepackage[numbers,super,square,sort&compress]{natbib}
\bibpunct{[}{]}{,}{s}{}{,}
\usepackage{xurl}
\usepackage[unicode,colorlinks=true,linkcolor=black,urlcolor=black,citecolor=black,filecolor=black]{hyperref}
\newcommand{\ReviewMark}[1]{}\newcommand{\GapMark}[1]{}
\makeatletter
\let\ArticleNormalSize\normalsize
\renewcommand{\normalsize}{\ArticleNormalSize
  \abovedisplayskip=12pt plus 2pt minus 2pt
  \belowdisplayskip=12pt plus 2pt minus 2pt
  \abovedisplayshortskip=7pt plus 2pt minus 1pt
  \belowdisplayshortskip=8pt plus 2pt minus 1pt}
\normalsize
\def\Eqfill@{\arrowfill@\Relbar\Relbar\Relbar}
\newcommand{\xlongequal}[1]{\ext@arrow 0099\Eqfill@{}{#1}}
\let\OriginalMakeCaption\@makecaption
\long\def\@makecaption#1#2{\OriginalMakeCaption{\footnotesize #1}{\footnotesize #2}}
\renewcommand{\@maketitle}{\vbox{\hsize\textwidth\linewidth\hsize
  \hrule height .7pt\vskip12pt\centering
  {\Large\bfseries\@title\par}\vskip10pt\hrule height .7pt\vskip10pt
  {\large Weishuo Liu$^{1,\ddagger}$\quad Runze Mao$^{1}$\quad Jian Fang$^{2,\dagger}$\quad Zhi-X Chen$^{1,3,*}$\par}
\vspace{5pt}
{\small $^{1}$School of Mechanics and Engineering Science, Peking University, Beijing 100871, China\par}
{\small $^{2}$LHD, Institute of Mechanics, Chinese Academy of Sciences, Beijing 100190, China\par}
{\small $^{3}$AI for Science Institute, Beijing 100080, China\par}
\par\vskip4pt}}
\makeatother
\title{On the dynamical information proper to an eddy-viscosity\\formulation and its representational restrictions}
\hypersetup{pdfauthor={Weishuo Liu, Runze Mao, Jian Fang and Zhi-X Chen},pdftitle={On the dynamical information proper to an eddy-viscosity formulation and its representational restrictions}}
\author{Weishuo Liu \and Runze Mao \and Jian Fang \and Zhi-X Chen}\date{}
\begin{document}
\typeout{BODY-SETTINGS: font=\csname f@size\endcsname, baseline=\the\baselineskip}
\maketitle
\thispagestyle{plain}
% Author information is attached to the first page, below the body text.
\begingroup
\renewcommand{\thefootnote}{\fnsymbol{footnote}}
\footnotetext[1]{Corresponding author: \href{mailto:chenzhi@pku.edu.cn}{\textcolor{blue}{\texttt{chenzhi@pku.edu.cn}}} (Zhi-X Chen).}
\footnotetext[2]{Co-corresponding author: \href{mailto:jianfang@imech.ac.cn}{\textcolor{blue}{\texttt{jianfang@imech.ac.cn}}} (Jian Fang).}
\footnotetext[3]{First author: \href{mailto:liuweishuo@pku.edu.cn}{\textcolor{blue}{\texttt{liuweishuo@pku.edu.cn}}} (Weishuo Liu).}
\endgroup

\begingroup
\let\quotation\quote\let\endquotation\endquote
\begin{abstract}
Since the introduction of the Boussinesq hypothesis, eddy-viscosity closures have demonstrated their significance in Reynolds-averaged Navier-Stokes modeling. Advancing such formulations requires addressing two fundamental questions: what dynamical information an eddy viscosity is required to reproduce, and to what extent it can represent that information. From a unified perspective, we formalize a viscosity-strain framework that takes the Reynolds-stress tensor, the turbulent forcing, and its curl as inversion targets, preserving the classical shear intuition while progressively filtering out information irrelevant to driving the mean flow. In a controlled analytical construction, this filtering improves velocity recovery, while an unattainable driving component imposes an irreducible error and exposes the representational restriction of the formulation. Evaluations in periodic-hill flows further substantiate these findings, with curl matching achieving the most accurate velocity recovery and reducing eddy-viscosity fluctuations where the inverse operator weakens. Taken together, the contributions of this study lie in three aspects. At the practical level, the three inversions are further consolidated and shown to achieve successively improved recovery capability from tensor through force to curl. At the physical level, the information-filtering mechanism is recognized as beneficial to eddy-viscosity inversion and forward recovery, with its effect persisting under representational restrictions. At the methodological level, future modeling efforts can be framed around two jointly considered perspectives, specified as the governing information of mean-flow dynamics and the representational restrictions of the closure structure.

\end{abstract}
\endgroup
\section{Introduction}
% Author introduction 2026-11-20, original corresponding citations restored.
In 1877, Boussinesq conceptualized the momentum transport of turbulent fluctuations as an equivalent viscous effect acting on the mean flow, known as the eddy-viscosity hypothesis \citep{Boussinesq1877EauxCourantes}. 
Its underlying physical intuition can be found in the shearing process of the mean flow \citep{Prandtl1925DevelopedTurbulence}, through which turbulent energy is extracted to sustain the motion of turbulence \citep{Mansour1988ReynoldsBudgets}. 
In the original simple-shear configuration $U(y)$, the eddy viscosity distribution yields the stress-to-shear-rate relation \citep{Pope2000TurbulentFlows}:
\[
\nu_t=-\frac{\overline{u'v'}}{\mathrm dU/\mathrm dy},
\]
which not only provides a mathematical definition but, more importantly, ensures an accurate recovery of the mean velocity \citep{Eyink2008VorticityCascade}. It thus establishes a fundamental principle for determining eddy-viscosity distributions: further developed strategies are expected to return this analytical result under this shear condition.

Beyond this, eddy-viscosity closures have preserved their enduring significance in engineering practice \citep{Wilcox1988,Menter1994SST,LaunderSpalding1974,SpalartAllmaras1994}, providing useful predictions \citep{Menter2003IndustrialSST,Eisfeld2015SecondMomentVerification} with manageable costs \citep{Spalart2023OldFashioned,RumseyColeman2022Symposium} and robust convergence \citep{Menter2003IndustrialSST,Brener2021Conditioning}. Building upon this, subsequent developments have evolved toward extended tensorial representations \citep{Pope1975GEVH,GatskiSpeziale1993EASM} while being integrated with data-driven techniques \citep{Singh2017AugmentedSA,Duraisamy2019Data,Rincon2025ProgressiveSST}. 

Yet, it is precisely when data-driven methods have achieved sufficient fitting capability that the problem of explicitly introducing the forcing alone has been recognized. The Reynolds-averaged Navier-Stokes (RANS) equations would amplify the source-term errors into noticeable mean-flow discrepancies upon forward simulation \citep{Thompson2016DNS,Poroseva2016RANSDNS,Wu2019IllConditioning}, while implicit treatment in a viscous-operator form is needed for robust error control and numerical convergence \citep{Wu2018PIML,Wu2019IllConditioning,Brener2021Conditioning}. Based on these underlying recognitions, developing a rational formulation of viscous closures remains as a critical imperative in turbulence modeling.

To this end, a logical perspective is to reformulate the closure problem within a structured framework, positioning the determination of an optimal eddy-viscosity distribution beyond purely technical data fitting, so as to understand how this representation embeds the dynamical information governing mean-flow recovery. Therefore, the present study formalizes a viscosity-strain framework as an inverse problem under a prescribed mean flow and matching target, which can be posed as:

\[
\underset{\nu_t}{\operatorname{minimize}}\;
\left\|\mathcal O\!\left(\nu_t\mathbf S\right)-T\right\|,
\]

\begin{samepage}
where $\nu_t$ is the unknown eddy viscosity, $\mathbf S$ is the reference strain-rate tensor, and $\mathcal{O}$ is the operator acting on the composite $\nu_t\mathbf S$ to approximate the target $T$. Within this framework, two fundamental questions must be addressed:
\begin{itemize}
\item (A) what target should be selected to capture the information required for accurate mean-flow recovery?
\item (B) to what extent can the viscosity-strain formulation reproduce the selected target?
\end{itemize}
\end{samepage}

For target selection (question A), the most intuitive choice is the Reynolds-stress tensor. Its constitutive representation progresses from linear relations \citep{Pope2000TurbulentFlows} to tensorial polynomials \citep{Pope1975GEVH,GatskiSpeziale1993EASM}, while being complemented by data-driven extensions \citep{Ling2016TBNN,Weatheritt2017Algebraic}. 
More specifically, the stress divergence directly enters the mean momentum equation \citep{WuZhouWu1996ReducedStress}, providing a more dynamically relevant target that leads to improved mean-flow prediction \citep{Cruz2019RFV,BerroneOberto2022VBNN,Amarloo2022RFV}.
Beyond matching the complete turbulent forcing, the incompressibility constraint confines the velocity-driving effect to the solenoidal component via Leray projection, while the potential component is absorbed into the pressure \citep{Leray1934,ChorinMarsden1993FluidMechanics,Temam2001NavierStokes}. Consistent with the Helmholtz--Hodge decomposition \citep{Perot1999BodyForce,Gauger2019PressureRobust} and the Gauss--Appell interpretation \citep{Duraisamy2025Gauss}, taking the curl of the forcing removes this pressure-equivalent gradient contribution, offering a target more closely aligned with velocity recovery.

Regarding the representational capacity of eddy viscosity (question B), existing studies mainly focus on developing inverse methods; for the targets discussed above, these include pointwise Reynolds-stress fitting \citep{Wu2018PIML,Wu2019IllConditioning}, force-mismatch minimization \citep{Sarras2024MomentumConsistent}, and curl-based elastic shear-modulus reconstruction \citep{Chibli2026CurlReconstruction}. Other approaches instead match observed quantities such as velocity or integral metrics \citep{Foures2014MeanFlowDA,Singh2017AugmentedSA,He2018ContinuousAdjoint,Brenner2022SparseRANSDA,Brenner2024CorrectiveForcing,Cato2023DAComparison,Patel2024MeanFlowPINN}. However, a systematic assessment of eddy-viscosity inversion across stress, force, and curl targets has yet to be conducted. Meanwhile, the eddy-viscosity representation is constrained by the structural mismatch between the target and the range of the strain-dependent operator, whose action also weakens as the mean strain vanishes. How these strain-dependent restrictions are reflected across different targets therefore remains to be clarified.

\clearpage
\begin{figure}[p]
\centering
\makebox[\linewidth][c]{\includegraphics[width=1.08\linewidth]{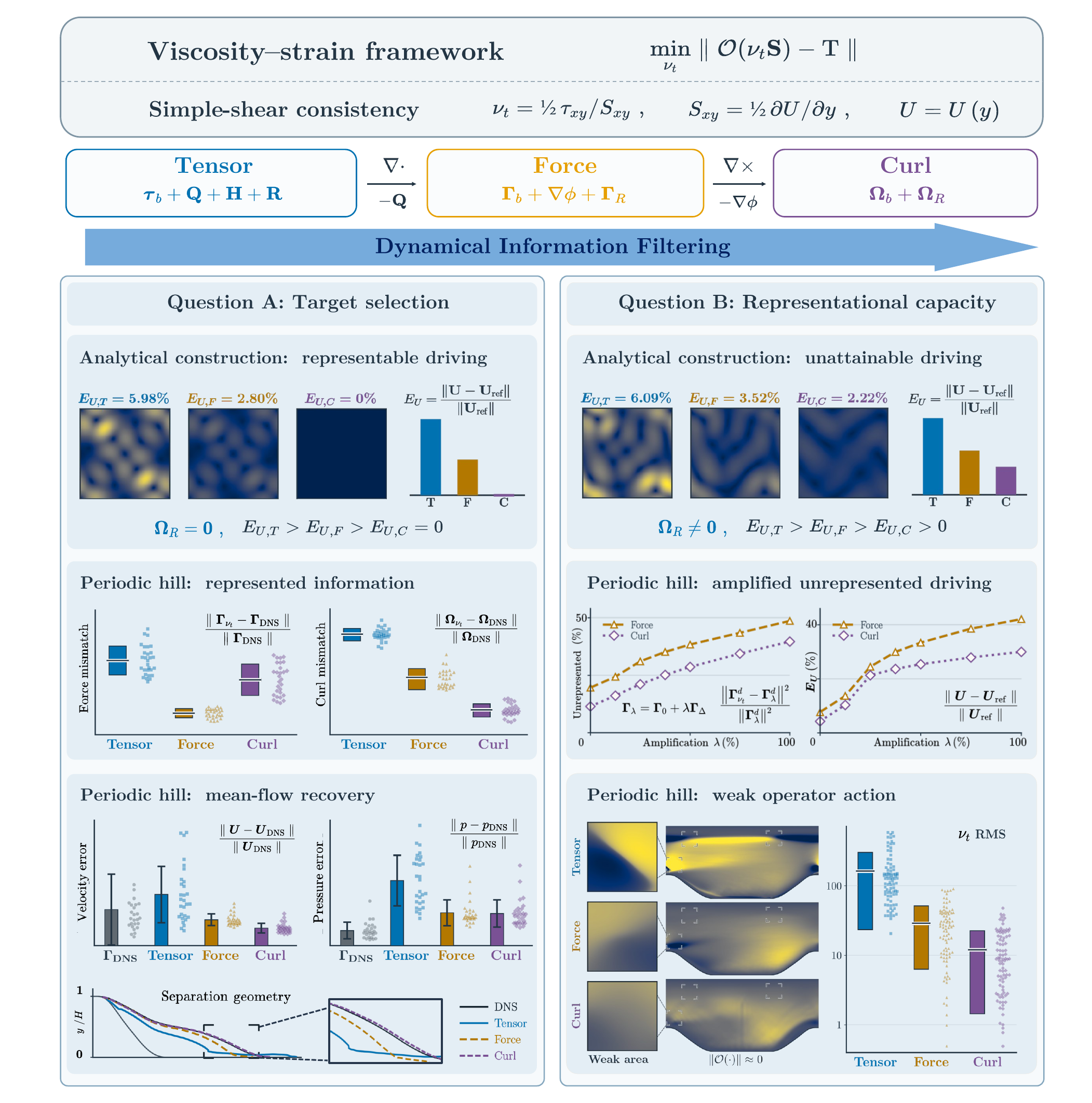}\hspace{2mm}}
\caption{Overview of the viscosity--strain framework, hierarchical target filtering, and the main analytical and periodic-hill results. Top: unified inverse formulation, simple-shear consistency (Sec.~\ref{sec:channel-flow}), and the three-level dynamical-information filtering chain from tensor to force and curl targets (Sec.~\ref{sec:three-inversions}), where divergence-free ($\mathbf Q$) and pressure-equivalent ($\mathbf H$, $\nabla\phi$) components are successively excluded while the unattainable driving ($\mathbf R$, $\boldsymbol\Gamma_R$, $\boldsymbol\Omega_R$) persists. Left column (target selection, question A): analytical velocity recovery without unattainable driving ($\boldsymbol\Omega_R=\mathbf0$, Sec.~\ref{sec:controlled-constructions}), together with periodic-hill target mismatches, mean-flow recovery errors, and reversed-flow separation geometry across 29 geometries (Sec.~\ref{sec:hill-batch-recovery}). Right column (representational capacity, question B): irreducible velocity-recovery error under unattainable driving ($\boldsymbol\Omega_R\neq\mathbf0$, Sec.~\ref{sec:controlled-constructions}), controlled amplification of unrepresented driving ($\boldsymbol\Gamma_\lambda=\boldsymbol\Gamma_0+\lambda\boldsymbol\Gamma_\Delta$, Sec.~\ref{sec:hill-driving-limits}), and local eddy-viscosity fluctuations in weak-operator regions ($\|\mathcal O(\cdot)\|\approx0$, Sec.~\ref{sec:hill-local-response}).}
\label{fig:manuscript-overview}
\label{fig:section4-roadmap}
\end{figure}
\clearpage

To address these questions, we evaluate three inversion formulations within the unified viscosity-strain framework (Fig.~\ref{fig:manuscript-overview}), presenting the associated theoretical derivations and numerical realizations across the corresponding targets. In the simple-shear configuration, all three inversions are proved to be analytically equivalent and return the stress-to-shear-rate relation, upholding the principle that reflects the physical intuition of eddy viscosity. 

Building upon this shared foundation, we address questions A and B by examining mean-flow recovery in a parametrically controlled analytical construction with hierarchically isolated components and selectively introduced unattainable driving. This analysis shows how hierarchical target selection progressively filters out non-driving fitting demands and directs the eddy viscosity toward information essential for mean-flow recovery, while unattainable driving imposes a common limitation in velocity recovery that cannot be eliminated by such target filtering alone (Fig.~\ref{fig:manuscript-overview}, analytical panels).

Correspondingly, the three inversions are further compared in periodic-hill flows against DNS reference data. Consistent with these analytical insights, the results confirm that force matching effectively reduces mean-flow errors relative to tensor matching, whereas curl matching lowers velocity errors further and more accurately reproduces the geometry of the reversed-flow region (Fig.~\ref{fig:manuscript-overview}, left periodic-hill panels). Moreover, curl matching exhibits its recovery advantage under amplified unrepresented driving and reduces unnecessary eddy-viscosity amplification in weak-operator regions (Fig.~\ref{fig:manuscript-overview}, right periodic-hill panels), indicating its potential as an alternative modeling target. In these comparisons, the efficacy of implicit viscous treatment is also substantiated in mean-flow recovery and numerical convergence, reinforcing the grounds for continued exploration of eddy-viscosity closures.

The remainder of the paper is organized as follows:
\begin{itemize}
\item \textbf{Section~\ref{sec:three-inversions}} presents the construction of the viscosity-strain framework and introduces the tensor, force, and curl matching targets, along with the derivation of their inverse equations and respective numerical implementations.

\item \textbf{Section~\ref{sec:channel-flow}} establishes the analytical equivalence of the three inversions in simple-shear flow and compares mean-flow recovery between the resulting eddy-viscosity fields and explicit DNS forcing using public channel-flow DNS datasets. All three inversions preserve the classical shear relation under their respective numerical implementations and accurately recover the mean flow.

\item \textbf{Section~\ref{sec:controlled-constructions}} introduces a parametrically controlled analytical construction to show how force and curl matching exclude divergence-free stress and pressure-equivalent forcing components, respectively (Sec.~\ref{sec:controlled-filtering}), and evaluates the resulting eddy-viscosity distributions and velocity recovery across varying magnitudes of isolated components and unattainable driving contributions (Sec.~\ref{sec:target-filtering-recovery}).

\item \textbf{Section~\ref{sec:periodic-hills}} extends the comparisons to periodic-hill flows by evaluating overall mean-flow recovery across the three inversions (Sec.~\ref{sec:hill-batch-recovery}), showing that force matching outperforms tensor matching, whereas curl matching further reduces velocity errors and better captures the reversed-flow geometry. Section~\ref{sec:hill-driving-limits} quantifies the unrepresented driving and assesses how its controlled amplification degrades mean-flow recovery, highlighting the relative advantage of curl matching. Section~\ref{sec:hill-local-response} examines local eddy-viscosity responses in weak-operator regions of the periodic-hill flow, demonstrating how target filtering diminishes sharp local partitioning and reduces eddy-viscosity fluctuations in actual flows.

\item \textbf{Section~\ref{sec:conclusions}} summarizes the main findings, highlights the potential of curl matching as an alternative modeling target, and outlines broader closure-modeling implications that jointly consider the decoupling of target dynamical information and the representational limits of the model structure.
\end{itemize}

\section{Methodology}
\label{sec:three-inversions}
This section formulates tensor, force, and curl matching within a unified viscosity-strain framework, derives their stationarity equations to expose the underlying strain-dependent operator structures, and specifies the forward calculations used to evaluate mean-flow recovery.

Consider an incompressible turbulent flow on a domain $\Omega$ with reference mean velocity $\mathbf{U}$ and Reynolds-stress tensor $\boldsymbol{\tau} = -\overline{\mathbf{u}'\mathbf{u}'}$. The corresponding mean strain-rate tensor is
\begin{equation}
\mathbf{S} = \frac{1}{2}\left[\nabla\mathbf{U} + (\nabla\mathbf{U})^{\mathsf{T}}\right],
\label{eq:strain-convention}
\end{equation}
and the turbulent forcing is $\boldsymbol{\Gamma} = \nabla\cdot\boldsymbol{\tau}$. Within the viscosity-strain framework, all three inversions are posed as the minimization of a common quadratic objective:
\begin{equation}
\min_{\nu_t}\; J(\nu_t), \qquad J(\nu_t) = \frac{1}{2}\int_{\Omega} \left\|\mathcal{O}(\nu_t\mathbf{S}) - \mathbf{T}\right\|^2 \,\mathrm{d}V,
\label{eq:matching-functional}
\end{equation}
where $\nu_t$ is the eddy-viscosity field to be determined, $\mathbf{S}$ is held fixed at the reference mean flow, $\mathcal{O}$ is the operator acting on the entire composite $\nu_t\mathbf{S}$, and $\mathbf{T}$ is the prescribed matching target. The three matching levels are summarized in Table~\ref{tab:matching-operators-targets}, defining the objectives $J_T$, $J_F$, and $J_C$, respectively.

% Full text-width, three-rule table; the table remains beside its introducing text.
\par\vspace{4pt}
\noindent\begin{minipage}{\linewidth}
\refstepcounter{table}\label{tab:matching-operators-targets}
\begin{center}
\small Table~\thetable: Matching operators and targets.
\end{center}
\vspace{-5pt}
\begingroup
\renewcommand{\arraystretch}{1.45}
\setlength{\tabcolsep}{8pt}
\dimen0=\dimexpr\linewidth-4\tabcolsep\relax
\begin{tabular}{@{}>{\centering\arraybackslash}m{.30\dimen0}>{\centering\arraybackslash}m{.40\dimen0}>{\centering\arraybackslash}m{.30\dimen0}@{}}
\noalign{\hrule height 0.8pt}
\noalign{\vskip 3pt}
\textbf{Matching level} & $\mathcal{O}(\nu_t\mathbf{S})$ & $\mathbf{T}$ \\
\noalign{\vskip 2pt\hrule height 0.4pt\vskip 3pt}
Tensor & $2\nu_t\mathbf{S}$ & $\boldsymbol{\tau}$ \\
Force & $\nabla\cdot(2\nu_t\mathbf{S})$ & $\boldsymbol{\Gamma}$ \\
Curl & $\nabla\times\nabla\cdot(2\nu_t\mathbf{S})$ & $\nabla\times\boldsymbol{\Gamma}$ \\
\noalign{\vskip 3pt\hrule height 0.8pt}
\end{tabular}
\endgroup
\end{minipage}
\par\vspace{6pt}

Because all three formulations act on the same viscosity-strain representation $2\nu_t\mathbf{S}$, moving from tensor to force and curl progressively filters the dynamical information that $\nu_t$ is required to reproduce; this process is referred to as \emph{target filtering} throughout this study.

To evaluate mean-flow recovery, each resulting eddy-viscosity field is held fixed while the mean velocity and pressure fields $(\mathbf{U}, p)$ are computed from the incompressible RANS equations,
\begin{equation}
(\mathbf{U}\cdot\nabla)\mathbf{U} = -\nabla p + \nabla\cdot\left[2(\nu + \nu_t)\mathbf{S}(\mathbf{U})\right] + \mathbf{f}_0, \qquad \nabla\cdot\mathbf{U} = 0,
\label{eq:mean-flow-recovery}
\end{equation}
where $p$ is the kinematic pressure, $\nu$ is the molecular kinematic viscosity, and $\mathbf{f}_0$ is the external driving (numerical details are given in Appendix~\ref{app:inverse-numerics}). In the explicit-forcing comparison, the modeled viscous term $\nabla\cdot(2\nu_t\mathbf{S})$ in Eq.~\eqref{eq:mean-flow-recovery} is replaced by the fixed reference forcing $\boldsymbol{\Gamma}$. For each configuration, the inversions and forward calculations share the same geometry and physical setup (including molecular viscosity, boundary conditions, and the prescribed external driving or flow-rate constraint), and recovery errors are evaluated against the reference mean velocity and pressure fields.

\subsection{Tensor matching}
\label{sec:tensor-matching}
At the tensor level, $\mathcal{O}(\nu_t\mathbf{S}) = 2\nu_t\mathbf{S}$ and $\mathbf{T} = \boldsymbol{\tau}$. Adopting the Frobenius inner product for tensor fields, the first variation of $J_T$ in Eq.~\eqref{eq:matching-functional} gives
\begin{equation}
\delta J_T = \int_{\Omega} \left[4(\mathbf{S}:\mathbf{S})\nu_t - 2\mathbf{S}:\boldsymbol{\tau}\right]\delta\nu_t\,\mathrm{d}V.
\label{eq:tensor-variation}
\end{equation}
Wherever $\mathbf{S}:\mathbf{S} > 0$, stationarity ($\delta J_T = 0$) yields the pointwise algebraic relation
\begin{equation}
\nu_t = \frac{\mathbf{S}:\boldsymbol{\tau}}{2\mathbf{S}:\mathbf{S}},
\label{eq:tensor-pointwise}
\end{equation}
which corresponds to the pointwise least-squares estimate of \citet{Wu2019IllConditioning}.

Because $\mathbf{S}:\mathbf{S}$ appears in the denominator of Eq.~\eqref{eq:tensor-pointwise}, this algebraic projection becomes highly sensitive where the local strain rate approaches zero. To avoid this division structure, we introduce a spatial gradient term to couple the eddy-viscosity field, leading to the regularized objective
\begin{equation}
J_T^{\mathrm{reg}}(\nu_t) = J_T(\nu_t) + \frac{1}{2}\int_{\Omega} D_T |\nabla\nu_t|^2\,\mathrm{d}V,
\label{eq:tensor-regularized-functional}
\end{equation}
where $D_T \ge 0$ governs the strength of the spatial coupling. Taking the first variation and integrating by parts yields the interior stationarity condition, which reformulates the pointwise division into a spatially coupled differential equation:
\begin{equation}
-\nabla\cdot(D_T\nabla\nu_t) + 4(\mathbf{S}:\mathbf{S})\nu_t = 2\mathbf{S}:\boldsymbol{\tau},
\label{eq:tensor-diffusion-reaction}
\end{equation}
where the sensitivity associated with near-zero division is regularized by the diffusive principal part. The corresponding boundary condition and numerical treatment are detailed in Appendices~\ref{app:force-principal} and~\ref{app:numerical-solution}.

\subsection{Force matching}
\label{sec:force-matching}
At the force level, $\mathcal{O}(\nu_t\mathbf{S}) = \nabla\cdot(2\nu_t\mathbf{S})$ and $\mathbf{T} = \boldsymbol{\Gamma}$, so the inversion directly constrains the turbulent forcing entering the mean momentum balance. With the force residual defined as
\begin{equation}
\mathbf{r}_F = \nabla\cdot(2\nu_t\mathbf{S}) - \boldsymbol{\Gamma},
\label{eq:force-residual}
\end{equation}
taking the first variation of $J_F$ and integrating by parts gives
\begin{equation}
\delta J_F = -2\int_{\Omega} \delta\nu_t\,\mathbf{S}:\nabla\mathbf{r}_F\,\mathrm{d}V + 2\int_{\partial\Omega} \delta\nu_t\,\mathbf{n}\cdot(\mathbf{S}\mathbf{r}_F)\,\mathrm{d}A,
\label{eq:force-variation}
\end{equation}
where $\mathbf{n}$ is the outward unit normal. Fixed boundary values of $\nu_t$ enforce $\delta\nu_t = 0$, periodic boundary contributions cancel, and boundaries with unconstrained variations yield the natural condition $\mathbf{n}\cdot(\mathbf{S}\mathbf{r}_F) = 0$.

The interior stationarity condition $\mathbf{S}:\nabla\mathbf{r}_F = 0$ expands into a conservative diffusion-reaction equation suited to finite-volume discretization (Appendix~\ref{app:force-principal}):
\begin{equation}
\nabla\cdot(\mathbf{S}^2\nabla\nu_t) + \left[\mathbf{S}:\nabla(\nabla\cdot\mathbf{S})\right]\nu_t = \frac{1}{2}\mathbf{S}:\nabla\boldsymbol{\Gamma}.
\label{eq:force-diffusion}
\end{equation}
Here, $\mathbf{S}^2$ defines a positive-semidefinite, tensorial diffusivity, while the reaction coefficient $\mathbf{S}:\nabla(\nabla\cdot\mathbf{S})$ reflects the spatial variation of the reference strain. Unlike the prescribed spatial coupling in Eq.~\eqref{eq:tensor-diffusion-reaction}, the diffusive principal part in Eq.~\eqref{eq:force-diffusion} exists intrinsically within the force-matching operator (yet this diffusive action diminishes where $\mathbf{S}$ approaches zero, an instance of what is referred to more generally as \emph{weak operator action} in this study). The corresponding conservative form of the natural boundary condition is detailed in Appendix~\ref{app:force-principal}.

\subsection{Curl matching}
\label{sec:curl-matching}
At the curl level, $\mathcal{O}(\nu_t\mathbf{S}) = \nabla\times\nabla\cdot(2\nu_t\mathbf{S})$ and $\mathbf{T} = \nabla\times\boldsymbol{\Gamma}$, so $J_C$ measures the mismatch in the curl of the turbulent forcing. Taking the curl removes pressure-equivalent gradient contributions from the matching target, focusing the inversion on the solenoidal, velocity-driving component.

In general three-dimensional form, the $k$-th component of the curl residual $\mathbf{r}_C = \nabla\times\nabla\cdot(2\nu_t\mathbf{S}) - \nabla\times\boldsymbol{\Gamma}$ is
\begin{equation}
(r_C)_k = 2\epsilon_{klm}\partial_l\partial_j(\nu_t S_{mj}) - \epsilon_{klm}\partial_l\Gamma_m, \qquad k = 1, 2, 3,
\label{eq:curl-3d-residual}
\end{equation}
where $\epsilon_{klm}$ is the Levi-Civita symbol ($\epsilon_{123} = 1$) and repeated spatial indices are summed from $1$ to $3$. Defining a symmetric coefficient tensor $\mathbf{K}_k$ for each component as
\begin{equation}
(K_k)_{ij} = \epsilon_{kim}S_{mj} + \epsilon_{kjm}S_{mi},
\label{eq:curl-K-definition}
\end{equation}
allows every residual component to be written in conservative flux form (Appendix~\ref{app:curl-principal}):
\begin{equation}
(r_C)_k = \nabla\cdot\left[\mathbf{K}_k\nabla\nu_t + \nu_t(\nabla\cdot\mathbf{K}_k)\right] - (\nabla\times\boldsymbol{\Gamma})_k, \qquad k = 1, 2, 3,
\label{eq:curl-general-flux}
\end{equation}
where $(\nabla\cdot\mathbf{K}_k)_i = \partial_j (K_k)_{ij}$.

Minimizing $J_C = \frac{1}{2}\int_{\Omega} \|\mathbf{r}_C\|^2\,\mathrm{d}V$ and integrating by parts twice yields the general interior stationarity condition
\begin{equation}
\sum_{k=1}^{3} (K_k)_{ij}\partial_i\partial_j (r_C)_k = 0.
\label{eq:curl-general-stationarity}
\end{equation}
Because $\mathbf{S}$ is symmetric, each $\mathbf{K}_k$ is symmetric and trace-free, and therefore possesses eigenvalues of opposite signs wherever it is nonzero. Unlike the positive-semidefinite diffusivity $\mathbf{S}^2$ in Eq.~\eqref{eq:force-diffusion}, eliminating pressure-equivalent forcing shifts the underlying principal part to an indefinite structure of hyperbolic character, with characteristic directions governed by the reference strain. Details of the component expansion, the associated principal structure, and the numerical treatment are provided in Appendices~\ref{app:curl-principal} and~\ref{app:numerical-solution}.

Taken together, the three formulations within this unified framework illustrate how target selection changes the dynamical information assigned to $\nu_t$. Correspondingly, the mathematical structure of the inversion operator also takes distinct forms across the three levels, progressing from an algebraic (or regularized elliptic) relation at the tensor level, to an intrinsic diffusion-reaction equation at the force level, and to an indefinite, hyperbolic-type formulation at the curl level. It is worth emphasizing that the inversions remain constrained by the magnitude, orientation, and spatial variation of the reference strain $\mathbf{S}$, which governs both the representational capacity of the framework and the presence of weak-operator regions.

\section{Simple-shear consistency and numerical verification}
\label{sec:channel-flow}
In simple shear, the classical stress-to-shear-rate relation reflects the physical intuition of eddy viscosity and establishes a fundamental principle that generalized viscous formulations are expected to uphold. Through direct analytical derivation, tensor, force, and curl matching consistently return this same shear relation, preserving the underlying physical intuition and allowing the three formulations to be viewed as a rational extension of the eddy-viscosity definition. This analytical consistency is then verified numerically across ten channel-flow DNS datasets, confirming that all three inversions closely reproduce the theoretical viscosity profile and accurately recover the mean velocity even when explicit DNS forcing produces substantial errors.
\subsection{Consistency with the classical shear relation}
\label{sec:channel-common}
\label{sec:channel-equivalence}
Consider a simple-shear flow bounded by no-slip walls at $y = a$ and $y = b$, where all mean quantities vary only along $y$. The mean velocity and nonzero strain-rate components are
\begin{equation}
\mathbf{U} = (U(y), 0, 0), \qquad 2S_{xy} = 2S_{yx} = U'(y),
\label{eq:shear-kinematics}
\end{equation}
where primes denote differentiation with respect to $y$. For an eddy-viscosity profile $\nu_t(y)$, the only nonzero components of the eddy-viscosity stress $2\nu_t\mathbf{S}$ are $(2\nu_t\mathbf{S})_{xy} = (2\nu_t\mathbf{S})_{yx} = \nu_t U'$. With $\tau_{xy} = -\overline{u'v'}$ as the only nonzero turbulent shear stress, the turbulent force $\boldsymbol{\Gamma}$ and the eddy-viscosity force $\nabla\cdot(2\nu_t\mathbf{S})$ take the form
\begin{equation}
\boldsymbol{\Gamma} = \left(\frac{\mathrm{d}\tau_{xy}}{\mathrm{d}y},\, \frac{\mathrm{d}\tau_{yy}}{\mathrm{d}y},\, 0\right), \qquad
\nabla\cdot(2\nu_t\mathbf{S}) = \left(\frac{\mathrm{d}}{\mathrm{d}y}(\nu_t U'),\, 0,\, 0\right).
\label{eq:shear-forces}
\end{equation}

Introducing the shear-stress residual
\begin{equation}
r(y) = \nu_t(y)U'(y) - \tau_{xy}(y),
\label{eq:shear-endpoint-shear}
\end{equation}
both $\tau_{xy}$ and $\nu_t$ vanish at the no-slip walls, yielding $r(a) = r(b) = 0$. Evaluating Eq.~\eqref{eq:matching-functional} for the three matching levels in Table~\ref{tab:matching-operators-targets}, the objectives per unit wall area become
\begin{equation}
\begin{aligned}
J_T &= \int_a^b r^2\,\mathrm{d}y + \frac{1}{2}\int_a^b \left(\tau_{xx}^2 + \tau_{yy}^2 + \tau_{zz}^2\right)\mathrm{d}y,\\
J_F &= \frac{1}{2}\int_a^b (r')^2\,\mathrm{d}y + \frac{1}{2}\int_a^b \left(\frac{\mathrm{d}\tau_{yy}}{\mathrm{d}y}\right)^2\mathrm{d}y,\\
J_C &= \frac{1}{2}\int_a^b (r'')^2\,\mathrm{d}y.
\end{aligned}
\label{eq:shear-three-objectives}
\end{equation}

The effect of target filtering can already be observed in Eq.~\eqref{eq:shear-three-objectives}: moving from tensor to force removes $\tau_{xx}$ and $\tau_{zz}$ from the objective, and taking the curl further eliminates $\mathrm{d}\tau_{yy}/\mathrm{d}y$. Because the normal-stress contributions are independent of $\nu_t$, minimizing the $\nu_t$-dependent parts of Eq.~\eqref{eq:shear-three-objectives} yields
\begin{equation}
\begin{aligned}
\text{Tensor:} &\quad r = 0,\\
\text{Force:}  &\quad r' = 0 \implies r = C_0,\\
\text{Curl:}   &\quad r'' = 0 \implies r = C_1 y + C_0.
\end{aligned}
\label{eq:shear-common-conditions}
\end{equation}
Under the wall conditions $r(a) = r(b) = 0$, the integration constants vanish ($C_0 = C_1 = 0$), so all three formulations yield $r(y) = 0$. Wherever $U'(y) \ne 0$, they therefore return the classical eddy-viscosity relation:
\begin{equation}
\nu_t(y) = \frac{\tau_{xy}(y)}{2S_{xy}(y)} = \frac{-\overline{u'v'}(y)}{\mathrm{d}U/\mathrm{d}y}.
\label{eq:shear-common-viscosity}
\end{equation}

Moreover, this common solution preserves the exact turbulent shear contribution in the streamwise mean momentum balance:
\begin{equation}
\nu_t U' = \tau_{xy}.
\label{eq:shear-exact-stress}
\end{equation}
In simple shear, the streamwise momentum equation takes the form
\begin{equation}
\frac{\mathrm{d}}{\mathrm{d}y}\left(\nu U' + \tau_{xy}\right) = \frac{\partial p}{\partial x} - f_{0,x},
\label{eq:shear-reference-momentum}
\end{equation}
where the right-hand side represents the streamwise driving. Substituting Eq.~\eqref{eq:shear-exact-stress} into Eq.~\eqref{eq:shear-reference-momentum} yields
\begin{equation}
\frac{\mathrm{d}}{\mathrm{d}y}\left[(\nu + \nu_t)U'\right] = \frac{\partial p}{\partial x} - f_{0,x},
\label{eq:shear-frozen-recovery}
\end{equation}
which is precisely the forward RANS equation under this simple-shear configuration. Therefore, the reference mean velocity that satisfies Eq.~\eqref{eq:shear-reference-momentum} is also a solution of Eq.~\eqref{eq:shear-frozen-recovery}, and mean-velocity recovery is naturally ensured by this analytical eddy-viscosity profile.
\subsection{Numerical verification and mean-flow recovery}
\label{sec:channel-numerical}
The numerical verification uses ten plane-channel DNS datasets: four from JAXA \citep{Abe2009ChannelData}, three from Bernardini, Pirozzoli, and Orlandi (BPO)\citep{Bernardini2014Channel}, and three from Lee and Moser (LM)\citep{LeeMoser2015Channel}, covering $Re_\tau = 180\text{--}5186$, where $Re_\tau = u_\tau h/\nu$ with $h$ the channel half-height and $u_\tau$ the DNS friction velocity. All forward calculations impose the corresponding DNS bulk flow rate, with wall units normalized by $u_\tau$.

\begin{figure}[!htbp]
\centering
\includegraphics[width=\textwidth]{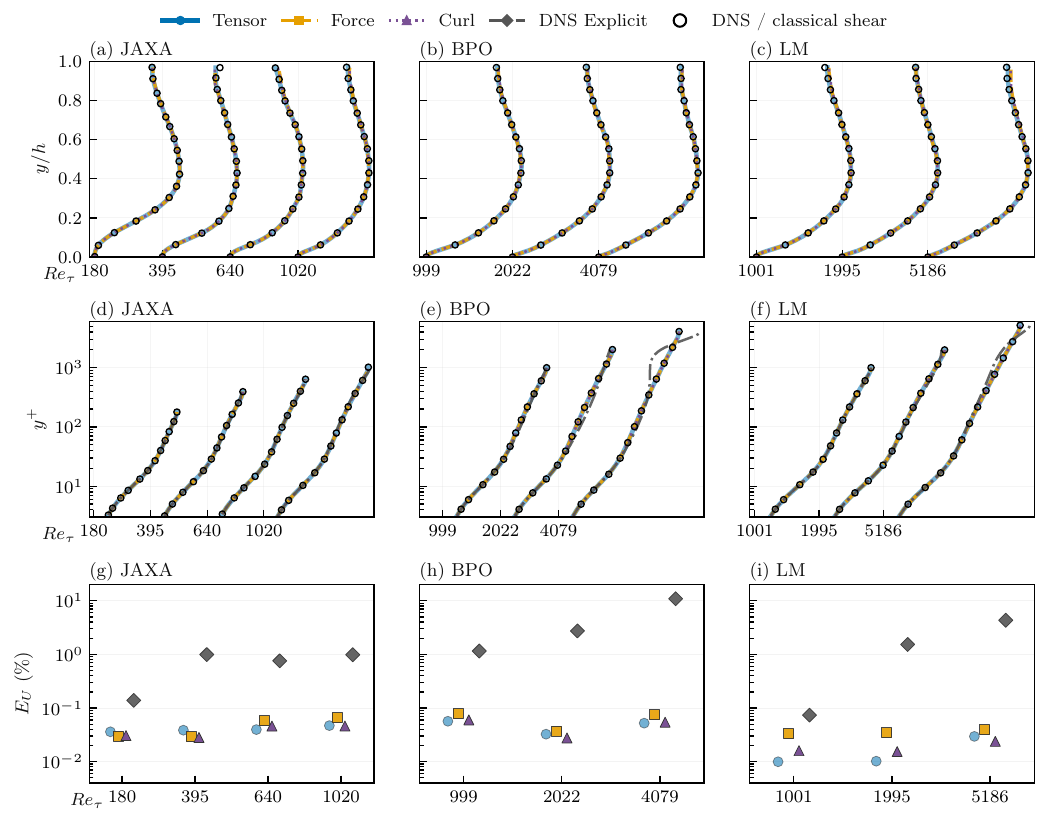}
\caption{Channel-flow inversion and mean-flow recovery across the JAXA, BPO, and LM DNS datasets. (a--c) Eddy-viscosity profiles from the three inversions compared with the classical shear relation. (d--f) Mean-velocity profiles recovered under the DNS bulk flow rate. (g--i) Velocity-recovery errors $E_U$ for the ten datasets. Profiles in (a--c) and (d--f) are horizontally shifted as $j + 14\nu_t/(u_\tau h)$ and $j + 0.08U^+$, respectively ($j = 0, 1, \dots$ in order of increasing $Re_\tau$, marked at each profile origin), with wall units and viscosity normalized by the DNS friction velocity $u_\tau$.}
\label{fig:channel-profiles}
\label{fig:channel-error-levels}
\label{fig:channel-detail}
\end{figure}

Across all ten datasets, the three inversions produce nearly identical eddy-viscosity profiles that closely follow the classical shear relation (Fig.~\ref{fig:channel-profiles}a--c). For velocity recovery, the eddy-viscosity fields accurately reproduce the DNS mean-velocity distributions across the entire Reynolds-number range (Fig.~\ref{fig:channel-profiles}d--f), with relative errors $E_U$ remaining below $0.079\%$ (Fig.~\ref{fig:channel-profiles}g--i). Here, the relative velocity-recovery error is defined as
\begin{equation}
E_U = \frac{\|\mathbf{U} - \mathbf{U}_{\mathrm{ref}}\|}{\|\mathbf{U}_{\mathrm{ref}}\|} \times 100\%,
\label{eq:velocity-recovery-error}
\end{equation}
where $\mathbf U_{\mathrm{ref}}$ is the reference mean velocity, and the norms use cell-volume weights over the flow domain.
By contrast, explicit DNS forcing exhibits noticeable deviations in the outer region at high $Re_\tau$ (Fig.~\ref{fig:channel-profiles}e,f), with errors reaching $10.90\%$ (BPO, $Re_\tau = 4079$; Fig.~\ref{fig:channel-profiles}h). These results confirm the analytical consistency in numerical calculations, while illustrating the numerical advantage of the implicit viscosity treatment in controlling error amplification compared with explicit forcing.

With simple-shear consistency established for the three inversions, their differences in dynamical information filtering and the associated representational capacity require further investigation. Therefore, a parametrically controlled analytical construction is introduced in the next section to clarify these aspects.

\FloatBarrier

\section{Target filtering and common representational limits}
\label{sec:controlled-constructions}
Beyond simple shear, this section addresses two core questions of the viscosity--strain framework: (A) what dynamical information should be matched for mean-flow recovery, and (B) to what extent the viscosity--strain representation can reproduce the selected target. As organized in Fig.~\ref{fig:section4-roadmap}, the analysis builds on a common stress decomposition that separates divergence-free and pressure-equivalent components from the remaining driving contribution. Specifically, Section~\ref{sec:controlled-filtering} introduces a parametrically controlled construction and presents the corresponding analytical results across the three targets, while Section~\ref{sec:target-filtering-recovery} evaluates the actual viscosity deviations and velocity recovery. Together, these analyses demonstrate both the velocity-recovery benefit of removing non-driving components and the common restriction imposed by an unattainable driving contribution.

\subsection{Parameterized construction and analytical results}
\label{sec:controlled-filtering}
To investigate the effects of target filtering and representational limits, we construct a parameterized reference stress family on the periodic domain $\mathcal D=[-\pi,\pi)^2$:
\begin{equation}
\begin{aligned}
\boldsymbol\tau &= 2\nu_b\mathbf S+\alpha\mathbf Q+\beta\mathbf H+\gamma\mathbf R,\\
\boldsymbol\Gamma &= \boldsymbol\Gamma_b+\beta\nabla\phi+\gamma\boldsymbol\Gamma_R,\\
\boldsymbol\Omega &= \boldsymbol\Omega_b+\gamma\boldsymbol\Omega_R,
\end{aligned}
\label{eq:v9-common-family}
\end{equation}
where $2\nu_b\mathbf S$ is a representable background stress (with force $\boldsymbol\Gamma_b$ and curl $\boldsymbol\Omega_b$), $\mathbf Q$ is divergence-free ($\nabla\cdot\mathbf Q=\mathbf0$), and $\mathbf H$ produces a pressure-equivalent force ($\nabla\cdot\mathbf H=\nabla\phi$). The addition $\gamma\mathbf R$ produces a pressure-free driving contribution that is unattainable within a prescribed eddy-viscosity representation space, with $\boldsymbol\Gamma_R=\nabla\cdot\mathbf R$ and $\boldsymbol\Omega_R=\nabla\times\boldsymbol\Gamma_R$. The parameters $\alpha$ and $\beta$ control the two non-driving components, while $\gamma$ sets the amplitude of the unattainable curl. Taking the divergence removes $\alpha\mathbf Q$, and taking the curl further removes $\beta\nabla\phi$, while the driving contribution controlled by $\gamma$ persists in all three matching targets. Under a fixed external driving $\mathbf f_0$, varying $\alpha$ and $\beta$ at fixed $\gamma$ leaves the reference strain unchanged. Increasing $\gamma$ causes the reference strain and the background viscosity $\nu_b$ to change as the momentum equation rebalances, introducing a larger unattainable component. The subsequent inversions and recovery evaluations are based on this updated reference state (details are given in Appendix~\ref{app:v9-reference-family}).

Under this construction, the three selected eddy-viscosity fields take the form:
\begin{equation}
\nu_{t,T}=\nu_b+\nu_{Q,T}+\nu_{H,T},\qquad
\nu_{t,F}=\nu_b+\nu_{H,F},\qquad
\nu_{t,C}=\nu_b,
\label{eq:v9-selected-coefficients}
\end{equation}
where $\nu_{Q,T}$, $\nu_{H,T}$, and $\nu_{H,F}$ denote the eddy-viscosity contributions induced by $\alpha\mathbf Q$ and $\beta\mathbf H$ at the indicated matching levels (definitions and derivations are given in Appendix~\ref{app:v7-orthogonality}). Moreover, when $\gamma\neq0$, the unattainable component induces irreducible lower bounds in both the matching objective and velocity recovery (Appendices~\ref{app:v7-orthogonality} and~\ref{app:v7-response}).

\subsection{Eddy-viscosity distributions and velocity recovery}
\label{sec:target-filtering-recovery}
\begin{figure}[!p]
\centering
\includegraphics[width=\textwidth]{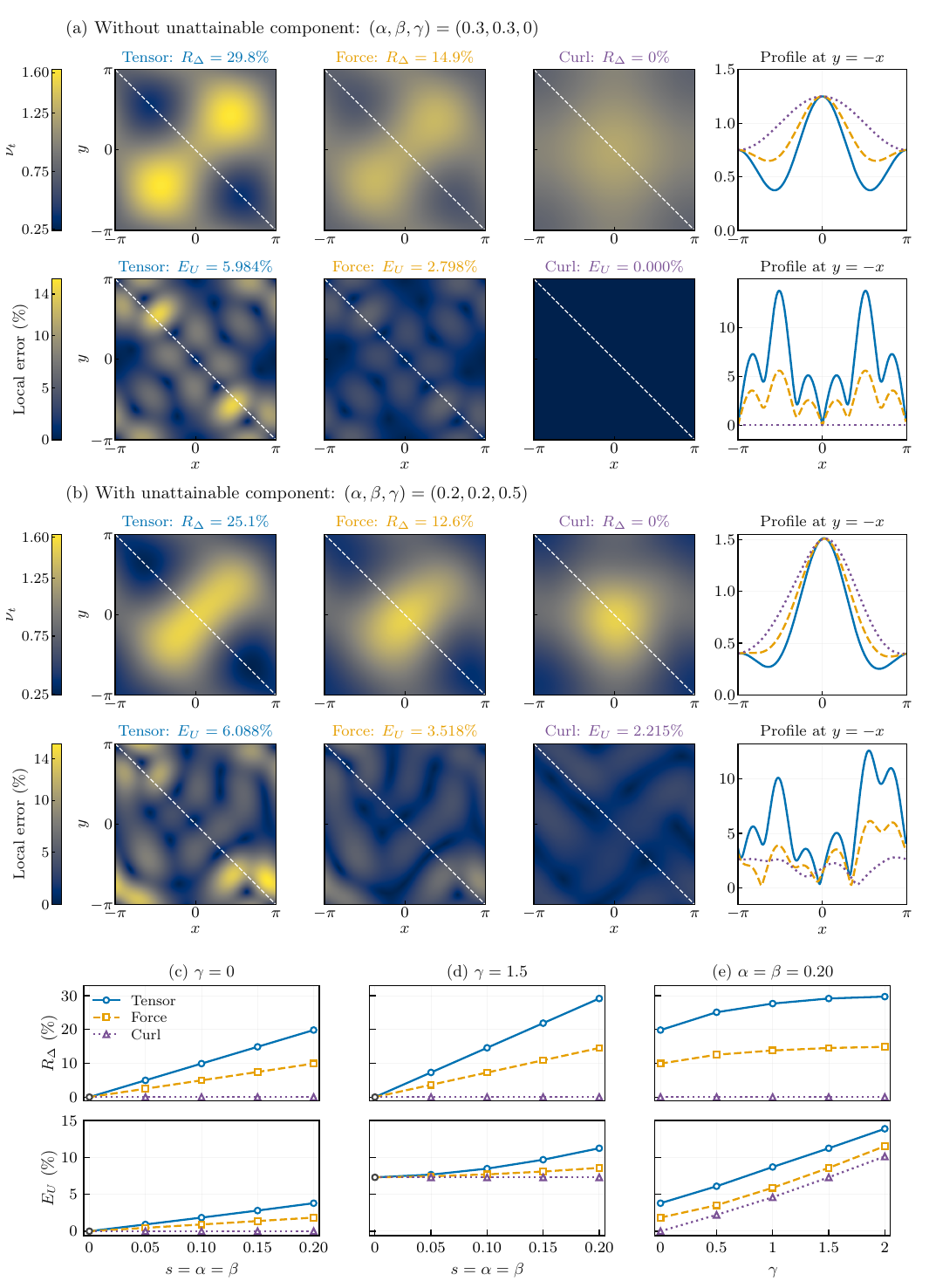}
\caption{Target filtering and velocity recovery in the parameterized periodic construction. (a,b) Eddy-viscosity (top row) and velocity-error (bottom row) distributions without ($\gamma=0$) and with ($\gamma=0.5$) an unattainable driving component, together with profiles along $y=-x$. (c,d) Relative viscosity deviations $R_\Delta$ (top) and velocity-recovery errors $E_U$ (bottom) as the filtered components $s=\alpha=\beta$ vary at fixed $\gamma$; all three methods share $R_\Delta=0\%$ and the same $E_U$ at $s=0$. (e) Corresponding $R_\Delta$ (top) and $E_U$ (bottom) as $\gamma$ varies at fixed $\alpha=\beta=0.20$.}
\label{fig:periodic-filtering-recovery}
\end{figure}

To quantify the departure from the background viscosity, we define the relative viscosity deviation
\begin{equation}
R_\Delta=\frac{\|\nu_t-\nu_b\|}{\|\nu_b\|}\times100\%.
\label{eq:relative-viscosity-deviation}
\end{equation}
Combined with Fig.~\ref{fig:periodic-filtering-recovery}(a,b), the effect of target filtering presented in Eq.~\eqref{eq:v9-selected-coefficients} can be clearly observed. Under tensor matching, the eddy viscosity needs to match both non-driving components, and the force-based inversion is affected by the pressure-equivalent component, while under curl matching, the inversion remains independent of both $\alpha$ and $\beta$ at fixed $\gamma$. Correspondingly, $R_\Delta$ vanishes for all three formulations at $s=0$ and decreases progressively from tensor to force to curl matching as $s=\alpha=\beta$ increases, with $R_{\Delta,C}$ remaining zero across $\gamma$ (Fig.~\ref{fig:periodic-filtering-recovery}a--e, top).

In the forward calculations, the impact of the non-driving components on velocity recovery through the altered eddy viscosity is also reflected. In particular, at $\gamma=0$, the extra non-driving components lead to $E_{U,T}=5.984\%$ and $E_{U,F}=2.798\%$ (Fig.~\ref{fig:periodic-filtering-recovery}a, bottom), whereas the driving information is fully captured by $\nu_{t,C}=\nu_b$, achieving exact recovery of the reference velocity ($E_{U,C}=0\%$). This exact recovery can be maintained when $E_{U,T}$ and $E_{U,F}$ are monotonically amplified by the increasing non-driving strength $s=\alpha=\beta$ (Fig.~\ref{fig:periodic-filtering-recovery}c, bottom).

\FloatBarrier

When $\gamma\neq0$, exact recovery is no longer achievable due to the irreducible lower bounds established in Section~\ref{sec:controlled-filtering}. As shown in Fig.~\ref{fig:periodic-filtering-recovery}(b, bottom) for $(\alpha,\beta,\gamma)=(0.2,0.2,0.5)$, target filtering still lowers $E_U$ from $6.088\%$ (tensor) to $3.518\%$ (force) and $2.215\%$ (curl). Consistent with these lower bounds, varying $s=\alpha=\beta$ at fixed $\gamma=1.5$ raises $E_{U,T}$ and $E_{U,F}$ from their common $s=0$ value of $7.297\%$, while leaving $E_{U,C}$ at this nonzero baseline (Fig.~\ref{fig:periodic-filtering-recovery}d, bottom), whereas increasing $\gamma$ at fixed $\alpha=\beta=0.20$ enlarges this irreducible error and raises $E_U$ across all three formulations even as $R_{\Delta,C}$ remains zero (Fig.~\ref{fig:periodic-filtering-recovery}e, bottom).

Taken together, these results illustrate how the three inversions filter dynamical information and recover the mean velocity with or without unattainable driving. Target filtering removes the non-driving contributions borne by the eddy viscosity and progressively improves velocity recovery, while unattainable driving exposes a common limitation of the viscosity--strain framework by leaving a recovery error that cannot be eliminated by filtering. Beyond this, realistic turbulent flows also contain local regions where $\mathbf S\to\mathbf0$ and the action of $\mathcal O(\cdot\,\mathbf S)$ weakens. This constitutes the other aspect of the representational restriction and is specifically assessed in Section~\ref{sec:hill-local-response}.

\section{Mean-flow recovery and representational limitations in periodic-hill flows}
\label{sec:periodic-hills}
Periodic-hill flows provide a practical scenario for assessing the matching framework with a statistically two-dimensional mean flow. Within this flow configuration, the reference strain and the driving force exhibit realistic spatial distributions, while unattainable driving contributions and weak operator action simultaneously persist. Therefore, the differences between the matching targets and the common limitations of the viscosity--strain representation can be examined together.

In this section, a database consisting of 29 geometrically parameterized periodic-hill DNS cases at a hill-based Reynolds number of \(Re_H=5600\) \citep{Xiao2020ParameterizedHills,TMRParameterizedHills} is adopted as the reference data. Based on this database, a systematic series of calculations is conducted at the same Reynolds number, covering explicit-force mean-flow recovery, viscosity inversions, and forward simulations under frozen eddy viscosity.

The first part addresses Question (A) through overall comparisons of mean-flow recovery (Sec.~\ref{sec:hill-batch-recovery}). Relative to tensor matching, force matching improves velocity and pressure recovery, whereas curl matching achieves the lowest velocity errors and better captures the geometry of the reversed-flow region; comparing the dynamical information preserved at each matching level further explains this progression. Meanwhile, the benefit of implicit viscous treatment in error control and numerical convergence is examined in cases with large explicit DNS-forcing errors.

To address Question (B), the remainder of this section examines the unrepresented driving and local eddy-viscosity demands within the actual-flow configuration. Following the analysis of Section~\ref{sec:controlled-constructions}, Section~\ref{sec:hill-driving-limits} quantifies the uncaptured velocity-driving component left by each inversion and uses controlled amplification to expose the common representational restriction, under which curl matching further exhibits its recovery advantage. Section~\ref{sec:hill-local-response} then examines the local eddy-viscosity responses and the observed filtering benefits in weak-strain regions.

\begin{figure}[!htbp]\centering

\includegraphics[width=\textwidth]{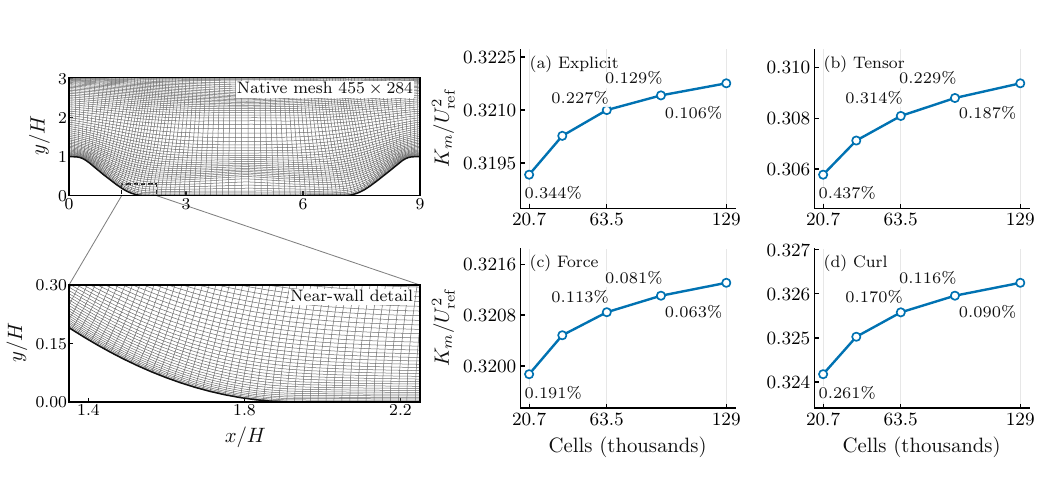}
\caption{Mesh and grid convergence for \((\alpha_h,L_x/H,L_y/H)=(1,9,3.036)\). Left: mesh overview and near-wall detail. (a--d) Normalized volume-averaged mean-flow kinetic energy and its change with refinement for explicit DNS forcing, tensor, force, and curl matching. The relative changes between adjacent meshes are \(\delta q=100|q_f-q_c|/|q_f|\), where \(f\) and \(c\) denote the finer and coarser meshes. Wall units use the reference first-cell gradient; mean spacings use wall-averaged shear and equal case weights.}
\label{fig:hill-mesh-convergence}
\end{figure}

For the batch calculations, body-fitted structured meshes are generated automatically with wall-normal clustering and elliptic smoothing (Fig.~\ref{fig:hill-mesh-convergence}). The wall-averaged first-cell-center \(y^+\) ranges from \(0.31\) to \(0.97\), with mean wall-unit spacings \(\overline{\Delta y^+}=3.42\) and \(\overline{\Delta x^+}=7.22\). Over five successively refined meshes, the mean-flow kinetic energy stabilizes across the forward calculations (Fig.~\ref{fig:hill-mesh-convergence}a--d). A Jacobian-free Newton--Krylov method is used to converge the fixed-point equations in the batch calculations, whereas the native block-coupled solver in foam-extend 5.0 \citep{foamExtend2022} is used in Section~\ref{sec:hill-batch-recovery} to illustrate the convergence difficulty encountered with explicit forcing.

\subsection{Matching targets and mean-flow recovery}
\label{sec:hill-batch-recovery}
\begin{figure}[!p]\centering
\setlength{\abovecaptionskip}{2pt}
\setlength{\belowcaptionskip}{0pt}
\includegraphics[width=\textwidth]{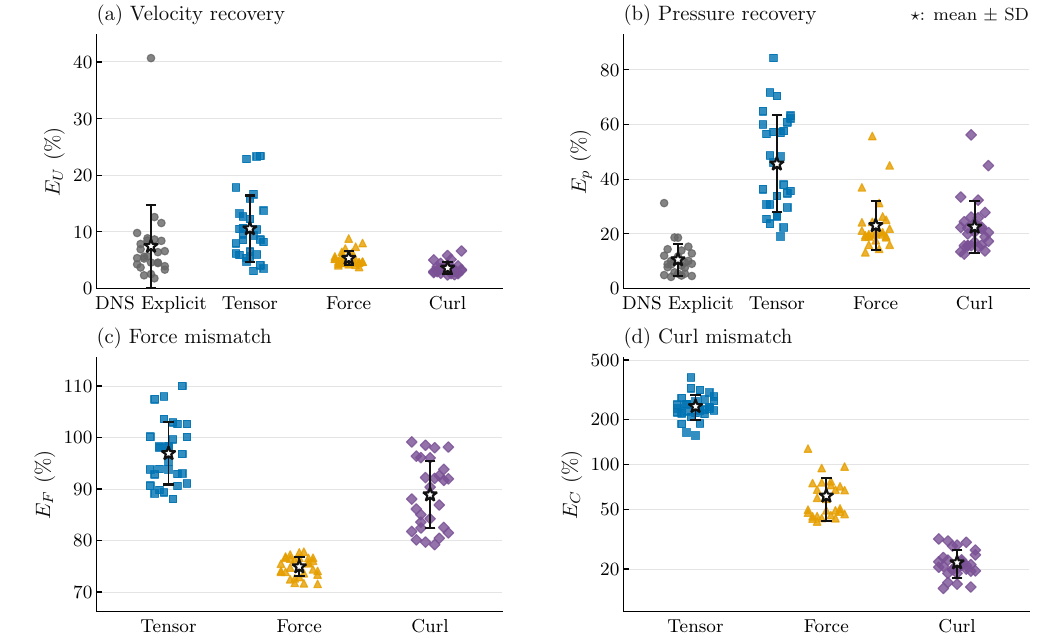}
\caption{Mean-flow recovery and target mismatches in periodic-hill flows. (a,b) Cell-volume-weighted velocity error $E_U$ and pressure error $E_p$ relative to DNS. The volume-weighted domain mean is removed from each pressure field. (c,d) Force and curl mismatches, normalized by the respective target norms. Points denote geometries, and stars and bars denote means and standard deviations. The recovery statistics include 26 converged explicit cases and 29 for each inversion.}
\label{fig:hill-overall-recovery}
\label{fig:hill-viscosity-matching}
\par\vspace{10pt}
\includegraphics[width=\textwidth]{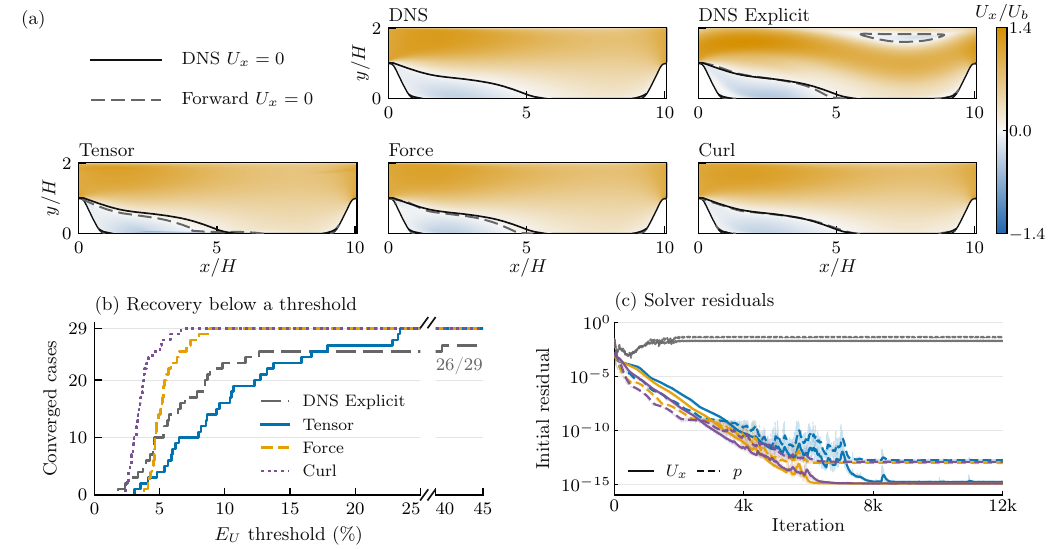}
\caption{Mean-flow recovery and convergence in $(\alpha_h,L_x/H,L_y/H)=(0.5,10.071,2.024)$. (a) Streamwise velocity for DNS and the four recovered fields; solid and dashed contours indicate the DNS and recovered internal $U_x=0$ boundaries. (b) Numbers of converged cases below each velocity-error threshold. (c) Native coupled-solver residuals at fixed bulk velocity over 12,000 iterations for all four forward calculations. Solid and dashed curves show the initial residuals of $U_x$ and $p$. For the three inversions, light and dark curves show raw values and 60-iteration log-space exponential moving averages, respectively; explicit residuals remain raw. Here $H$ is hill height and $U_b$ is crest bulk velocity.}
\label{fig:hill-recovery-convergence}
\label{fig:hill-explicit-source-response}
\end{figure}

To assess how target selection and implicit treatment affect mean-flow recovery, we compare forward calculations using explicit DNS forcing and frozen inverse eddy viscosity across the 29 geometries. Figure~\ref{fig:hill-overall-recovery} summarizes the resulting velocity error $E_U$ (Eq.~\eqref{eq:velocity-recovery-error}), pressure error $E_p$, and force and curl mismatches $E_F$ and $E_C$ (Appendix~\ref{app:quantitative-measures}).

Across the three inversions, the mean velocity error $E_U$ decreases from $10.58\%$ (tensor) to $5.36\%$ (force) and $3.62\%$ (curl), with curl matching closely recovering the mean velocity ($2.4\%$--$3.6\%$) in over half of the geometries (17 of 29; Fig.~\ref{fig:hill-overall-recovery}a). For pressure recovery, the corresponding mean error $E_p$ drops from $45.60\%$ to $23.07\%$ and $22.55\%$ (Fig.~\ref{fig:hill-overall-recovery}b). This progression can be explained by the dynamical information captured at each matching level, as quantified by the force and curl mismatches (Fig.~\ref{fig:hill-overall-recovery}c,d). Relative to tensor matching, force matching reduces both $E_F$ and $E_C$, corresponding to a substantial improvement in mean-flow recovery ($E_U$ and $E_p$). Yet with a higher $E_F$, curl matching further lowers $E_C$ and results in the lowest velocity error, preserving mainly the actual dynamical information driving the mean velocity.

The illustrated geometry demonstrates the benefit of implicit viscous treatment (Fig.~\ref{fig:hill-recovery-convergence}a,c), where explicit DNS forcing produces a velocity error of about \(40\%\) with additional upper-wall and distorted lower separations, while remaining oscillatory in the native coupled solver. By contrast, the three viscosity-based calculations match the reference flow more closely, markedly reduce the error, and show clean decay of the plotted residuals. Across the full database, frozen-viscosity calculations converge in all 29 geometries, while three explicit-forcing cases fail to converge (Fig.~\ref{fig:hill-recovery-convergence}b).

\FloatBarrier

\begin{figure}[!htbp]\centering

\includegraphics[width=\textwidth]{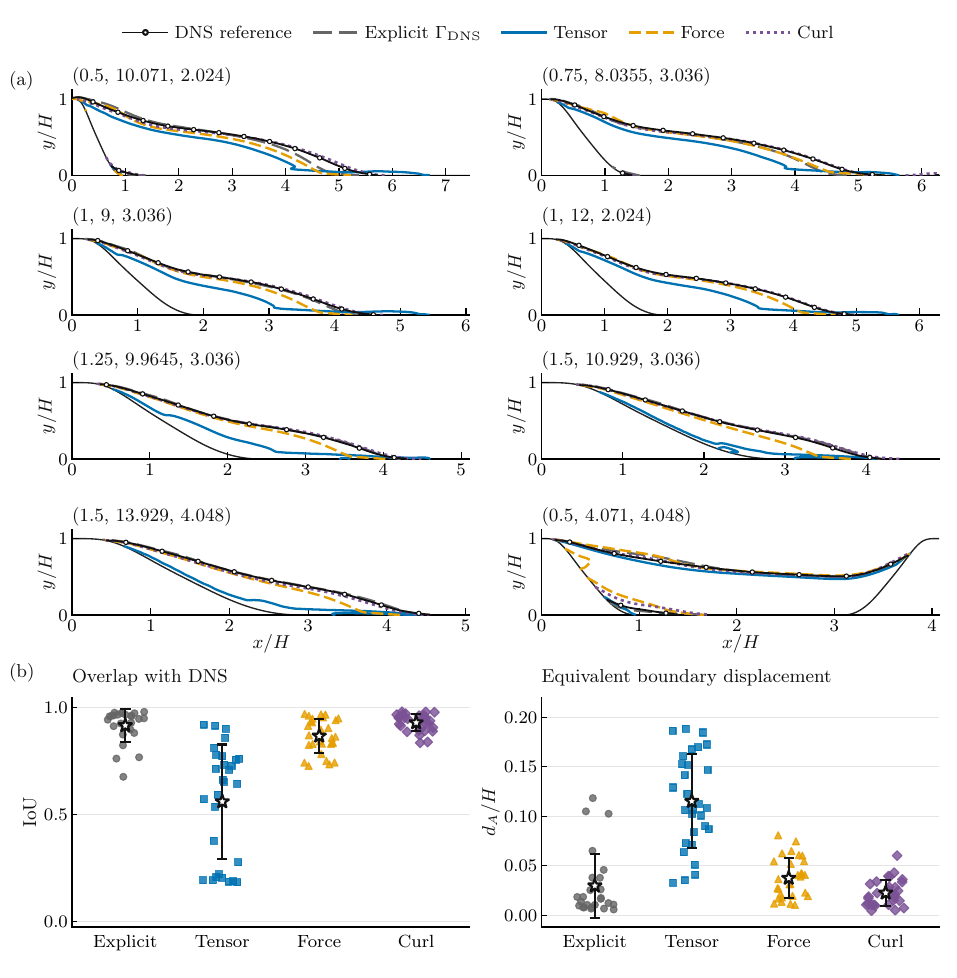}
\caption{Recovery of reversed-flow geometry. (a) DNS and recovered internal \(U_x=0\) contours in the eight geometries indicated by \((\alpha_h,L_x/H,L_y/H)\). (b) Region overlap with DNS and equivalent boundary displacement. The displacement is the complete symmetric-difference area divided by the total DNS internal boundary length. Stars and bars indicate means and standard deviations. Definitions are given in Appendix~\ref{app:quantitative-measures}.}
\label{fig:hill-reversed-geometry}
\end{figure}

Beyond these recovery statistics, the further advantage of curl matching can be observed in the geometry of the reversed-flow region (Fig.~\ref{fig:hill-reversed-geometry}a). Tensor matching largely misrepresents the separation geometry, while force matching preserves its basic shape but leaves noticeable positional offsets. The curl-matched separation boundaries closely follow DNS in both shape and position, even in geometries where explicit DNS forcing induces additional separations or strong distortion.

The separation statistics further confirm this improvement (Fig.~\ref{fig:hill-reversed-geometry}b; definitions in Appendix~\ref{app:quantitative-measures}). Relative to force matching, curl matching raises the mean region overlap (\(\mathrm{IoU}\)) from \(0.866\) to \(0.928\) and reduces the mean equivalent boundary displacement \(d_A\) by \(40.0\%\) (from \(0.0374H\) to \(0.0224H\)). Moreover, its mean separation statistics also outperform those of the converged explicit DNS-forcing cases, which give \(\mathrm{IoU}=0.914\) and \(d_A=0.0297H\).

\FloatBarrier

\subsection{Representational limitations in periodic-hill flows}
\label{sec:hill-representational-limits}
In periodic-hill flows, the representational limitations of the viscosity-strain formulation can be further investigated within the realistic flow structure. First, eddy viscosity alone is unable to capture the entire dynamical effect of the turbulent forcing, corresponding to the unattainable driving problem analyzed in Section~\ref{sec:controlled-constructions}. At the same time, actual flows typically contain regions where the local mean strain approaches zero; because the inversion depends on $\mathbf S$, the weakened operator action in such regions constitutes the other aspect of the representational restriction. Accordingly, Section~\ref{sec:hill-driving-limits} evaluates the unrepresented velocity-driving component and its impact on recovery under controlled amplification, whereas Section~\ref{sec:hill-local-response} examines local eddy-viscosity responses in weak-operator regions.

\subsubsection{Unrepresented driving and velocity recovery}
\label{sec:hill-driving-limits}
\begin{figure}[!htbp]\centering

\includegraphics[width=\textwidth]{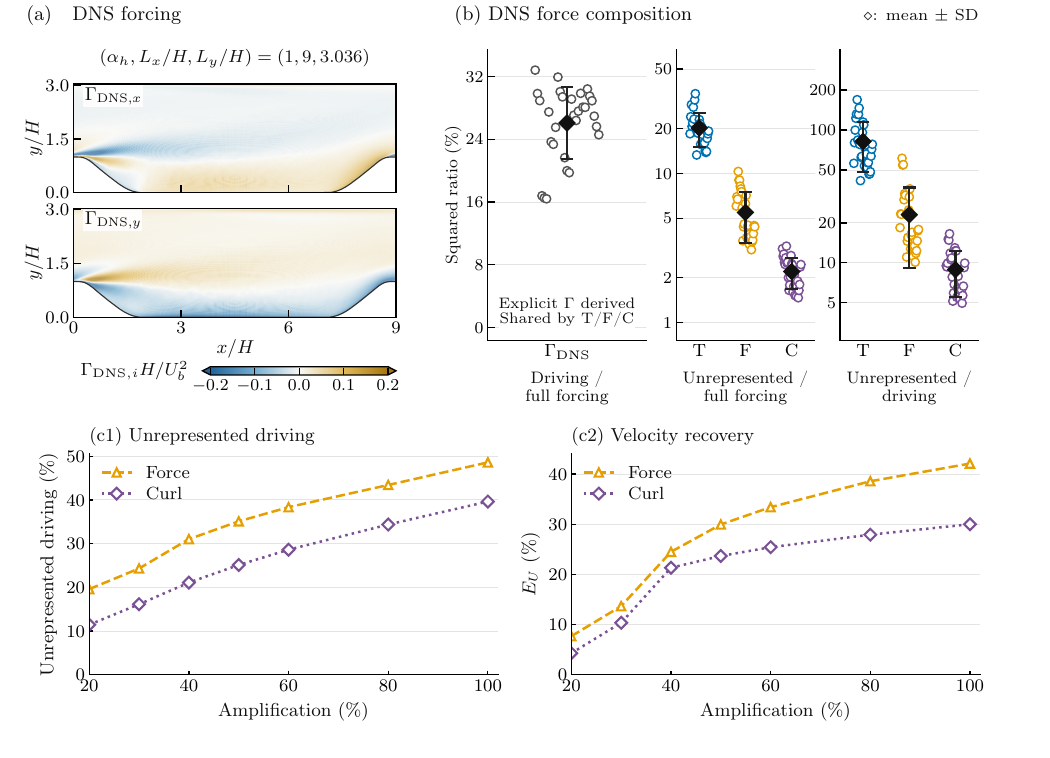}
\caption{Driving components and controlled mean-flow recovery under DNS forcing. (a) Components of the DNS forcing in the displayed geometry. (b) The driving ratio of the full forcing and the unrepresented ratios for tensor, force, and curl matching, with denominators indicated on the axes; diamonds and bars show means and standard deviations. (c1) Unrepresented driving ratio and (c2) velocity-recovery error for force and curl matching over the calculated amplification range. Amplification is normalized by the maximum prescribed forcing increment. Recovery uses the explicit-forcing reference flow at the same amplification. Ratios use squared norms, as defined in Appendix~\ref{app:quantitative-measures}.}
\label{fig:hill-driving-limits}
\end{figure}

The comparisons in Section~\ref{sec:hill-batch-recovery} show how target filtering progressively improves mean-flow recovery, motivating a direct assessment of the uncaptured velocity-driving component left by each inversion and its impact on recovery accuracy. Figure~\ref{fig:hill-driving-limits} examines the forcing composition across the 29 geometries together with the recovery response under controlled amplification of the unrepresented driving.

Overall, the composition statistics quantify the velocity-driving share of the DNS forcing and the uncaptured portion left by each inversion (Fig.~\ref{fig:hill-driving-limits}b; evaluated on a squared-norm basis in Appendix~\ref{app:quantitative-measures}). Within the DNS forcing, the velocity-driving component accounts for only about \(26.1\%\) of the total, leaving the majority with no direct contribution to the mean velocity. Through target filtering, the unrepresented ratio of this component decreases markedly from \(82.0\%\) (tensor) to \(23.1\%\) (force) and \(8.90\%\) (curl), showing that curl matching captures most of the driving information directly governing velocity recovery.

Because the unrepresented driving under curl matching remains modest in the original DNS flow, we introduce stronger representational demands in the representative geometry \((\alpha_h,L_x/H,L_y/H)=(1,9,3.036)\) (Fig.~\ref{fig:hill-driving-limits}a) by augmenting the forcing along this unrepresented direction,
\[
\boldsymbol\Gamma_\lambda=\boldsymbol\Gamma_0+\lambda\boldsymbol\Gamma_\Delta,
\qquad 0\le\lambda\le1,
\]
where \(\boldsymbol\Gamma_0\) is the original DNS forcing and \(\lambda\) scales the increment \(\boldsymbol\Gamma_\Delta\) up to its maximum applied magnitude, reported as an amplification percentage (\(100\lambda\%\)). For each amplification, an explicit-forcing reference flow is computed at \(Re_H=5600\) under the same bulk flow rate; this updated flow supplies the strain for the force and curl inversions and serves as the reference velocity for \(E_U\) in Eq.~\eqref{eq:velocity-recovery-error}.

Along this direction, both the unrepresented driving and the velocity error exhibit noticeable growth with amplification (Fig.~\ref{fig:hill-driving-limits}c1,c2), allowing the inversions to be distinguished under stronger representational limits. At the same time, curl matching shows an increasingly evident recovery advantage, lowering $E_U$ from $42.08\%$ (force) to $29.98\%$ at $100\%$ amplification. This difference can be explained by the large share of the pressure-equivalent component in the DNS forcing, as force matching is still required to fit that non-driving demand and leaves a larger portion of the velocity-driving force unrepresented. In comparison, curl matching removes this non-driving burden, directing the eddy viscosity to reproduce the information essential for velocity recovery. In this way, the controlled amplification further exposes the common representational limitation and demonstrates the growing benefit of target filtering, consistent with the behavior observed in Section~\ref{sec:target-filtering-recovery} (Fig.~\ref{fig:periodic-filtering-recovery}e).

\FloatBarrier

\subsubsection{Eddy-viscosity response in weak-operator regions}
\label{sec:hill-local-response}
\begin{figure}[!htbp]\centering
\includegraphics[width=\textwidth]{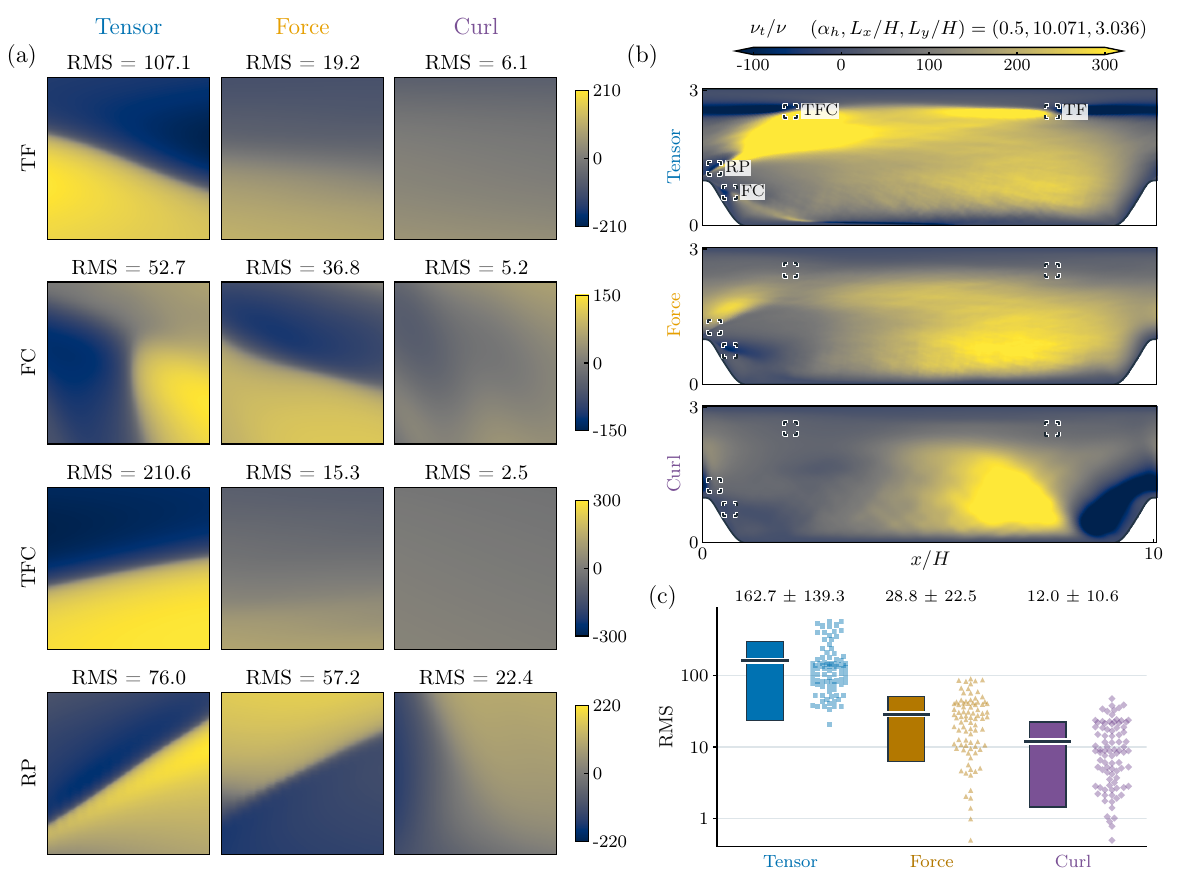}
\caption{Target filtering in weak-strain regions. (a) Local eddy-viscosity fluctuations normalized by $\nu$, with the volume-weighted mean removed separately within each window. Annotations give the corresponding fluctuation RMS, and the three targets share a color scale within each row. TF, FC, and TFC denote reductions mainly in the tensor-to-force step, force-to-curl step, and both steps, respectively; RP denotes a remaining partitioned distribution. (b) Inverse eddy-viscosity fields $\nu_t/\nu$ in $(\alpha_h,L_x/H,L_y/H)=(0.5,10.071,3.036)$, with the corresponding weak regions marked. (c) Local eddy-viscosity fluctuation RMS, with the volume-weighted window mean removed, in 87 weak-strain windows across 29 geometries. Filled bars span the mean $\pm$ standard deviation (annotated above), horizontal segments mark the means, and points show individual windows.}
\label{fig:hill-local-response}
\label{fig:hill-filtering-response}
\end{figure}

In periodic-hill flows, there exist local areas where the reference strain-rate tensor $\mathbf S$ approaches zero; the action of the matching operators is thus weakened due to their $\mathbf S$-dependent form. Under this configuration, such weak-strain regions typically appear within the separated flow behind the hill crest and often in the near-parallel shear zones of the upper channel. When this weakened operator action faces non-vanishing matching demands, the eddy viscosity can respond with large magnitudes. This behavior can be observed under tensor matching, where sharp positive-negative partitions of $\nu_t$ are formed in the marked regions as $\mathbf S$ passes through zero against finite $\boldsymbol\tau$ (Eqs.~\eqref{eq:tensor-pointwise} and~\eqref{eq:tensor-diffusion-reaction}; Fig.~\ref{fig:hill-local-response}a,b).

\begin{sloppypar}
To examine this behavior more specifically, the geometry $(\alpha_h,L_x/H,L_y/H)=(0.5,10.071,3.036)$ is presented, as it simultaneously demonstrates several typical responses where target filtering takes effect at different levels. Figure~\ref{fig:hill-local-response}(b) first shows the eddy-viscosity fields under the three targets, where the distribution becomes smoother and the weak-region partitioning is successively diminished as the target shifts from tensor through force to curl. In the zoomed-in observations (Fig.~\ref{fig:hill-local-response}(a)), the filtering effects are further quantified via the $\nu_t$ fluctuation RMS of the local partitioning patterns, which are categorized by the step producing the largest reduction.
\end{sloppypar}

For example, TF denotes the case where most of the fitting burden is removed as the target shifts from tensor to force, corresponding to an over fivefold drop in RMS. Similarly, FC refers to the force-to-curl reduction and TFC covers both steps, whereas RP demonstrates the ``remaining partitioned'' distribution with a less obvious RMS decrease. In the presented weak regions, each dominant filtering step lowers the local RMS by roughly fivefold or more, while the database-averaged fluctuation RMS is reduced by factors of $5.65$ and $2.40$ across the two steps, respectively (Fig.~\ref{fig:hill-local-response}c).

The reduction can be attributed to the elimination chain for additional matching demands (Eq.~\eqref{eq:v9-common-family}), which allows $\nu_t$ to carry less information irrelevant to the mean-flow dynamics. This indicates that the practical benefit of target filtering still remains where the representational capacity is restricted by weak operator action.

\FloatBarrier

% Author-refined conclusion supplied on 2026-11-10.
% Author C06 alignment retained; simple-shear paragraph and analytical paragraph grouping updated 2026-11-20 (R130).
\section{Conclusions}
\label{sec:conclusions}

In the spirit of the physical intuition of the Boussinesq hypothesis, this study reformulates the eddy-viscosity inversion by hierarchically filtering dynamically relevant information within a unified viscosity-strain framework. Within this framework, the existing tensor inversion can be formally incorporated, and the diffusive nature of the force inversion is analytically identified. More significantly, the curl of the turbulent forcing is introduced to isolate the velocity-driving component of the actual forcing, together establishing a three-level filtering mechanism for the underlying dynamical information.

In simple shear flows, the three inversions are proved to be analytically equivalent and return the classical stress-to-shear-rate relation. This equivalence is further verified numerically across channel-flow DNS datasets, where the resulting eddy-viscosity distributions closely reproduce the analytical relation and accurately recover the mean velocity even when explicit DNS forcing produces substantial errors. Together, these results substantiate the three formulations as a rational extension that preserves the physical intuition of shear-defined eddy viscosity, while offering preliminary evidence for the efficacy of implicit viscous treatment.

Based upon this shared foundation, two fundamental questions need to be further addressed: what dynamical information the eddy viscosity should be required to match, and whether the strain-dependent operator is capable of realizing such a match.

Motivated by these considerations, we leverage a parametrically controlled analytical construction to understand the filtering behavior across the three targets and the common restrictions of the viscosity-strain formulation. Under this construction, target filtering successively removes non-driving components from the matching target, leaving exact velocity recovery at the curl level unaffected by the filtered components. While the target contains an unattainable driving contribution, the viscosity-strain formulation exhibits an inherent restriction whereby complete velocity recovery becomes unachievable through target filtering alone.

With these analytical insights, the practical performance of the three inversions is evaluated in periodic-hill flows against DNS reference data. The benefits of target filtering are consistently confirmed, where force matching reduces the mean velocity error from $10.58\%$ (tensor) to $5.36\%$. Curl matching further lowers the error to $3.6\%$, closely recovering the mean velocity ($2.4\%$--$3.6\%$) in over half of the geometries (17 of 29). The corresponding capture of the reversed-flow geometry is likewise more accurate, substantiating the benefit of excluding the pressure-equivalent component.

Further analysis of the forcing composition shows that the unrepresented ratio of the velocity-driving component decreases markedly with target filtering and remains modest under curl matching ($8.90\%$). Under controlled amplification along the unrepresented direction, the common representational limitation is more distinctly exposed, while curl matching exhibits an increasingly evident velocity-recovery advantage, with the velocity error reduced by nearly $30\%$ (from $42.08\%$ to $29.98\%$) relative to force matching at high amplification.

Meanwhile, representational capacity is also restricted in local weak-operator regions. In the examined weak-strain regions, target filtering still remains effective by eliminating additional matching demands and reducing local eddy-viscosity fluctuations, with the two filtering steps lowering the database-averaged eddy-viscosity fluctuation RMS by factors of 5.65 and 2.40, respectively.

Beyond these major insights, the numerical investigations also demonstrate the practical benefits of implicit eddy-viscosity treatment in controlling error amplification and facilitating convergence, indicating that the prevailing reliance on viscosity-based formulations remains a pragmatic practice.

Synthesizing these findings, the overall insights and implications of this study can be summarized into three perspectives:

\begin{itemize}
\item At the operational level of eddy-viscosity modeling, this work substantiates the benefits of hierarchical target filtering and the potential advantages of curl-based inversions. Meanwhile, it explicitly examines representational limitations and demonstrates how target filtering eliminates additional matching demands under these restrictions. Furthermore, practical indications favoring force and curl targets in actual flows are established, with the latter potentially serving as an alternative modeling target in future efforts.

\item At the level of physical understanding, we argue that specific dynamical components should be explicitly distinguished, allowing model variables to bear a rational information load. Additional model variables can be introduced to accommodate distinct dynamics, rather than forcing variables to satisfy structurally unrepresentable demands.

\item At the level of methodology, we formalize a "dual-sided" modeling perspective. On the matching-target side, the independent dynamical information contained within specific targets should be rationally decoupled. On the model side, the actual representational space and the intrinsic limitations of the mathematical structure (such as the weak-operator regions identified in this study) must be considered and addressed.
\end{itemize}

Taken together, we suggest analyzing turbulence modeling challenges through this dual-sided perspective. For future modeling practices, it is advisable to first consider the specific dynamical information to be modeled, while simultaneously evaluating whether the model possesses the capability to represent it. In this way, we can more clearly understand the achievable dynamics of the model, as well as the failure boundaries of both its representational capacity and the inversion process, thereby avoiding modeling attempts beyond these limits.

\section*{Acknowledgements}
This work was supported by the National Natural Science Foundation of China (Grant Nos. 92270203, 52606002, 52276096, and 52441603) and the Boya Postdoctoral Fellowship of Peking University. W.L. gratefully acknowledges Prof. Xiaofeng Sun for support during his doctoral studies and for the inspiration that strengthened his confidence in pursuing variational methods, as well as Assoc. Prof. Feng Gao for helping him overcome numerous difficulties during that time.

\clearpage\appendix\numberwithin{equation}{section}
\section{Inverse-operator structure and numerical treatment}
\label{app:inverse-numerics}

\subsection{Force variation and diffusive principal part}
\label{app:force-principal}
Starting from the interior stationarity condition $\mathbf{S}:\nabla\mathbf{r}_F = 0$ in Eq.~\eqref{eq:force-variation} with $\mathbf{r}_F = \nabla\cdot(2\nu_t\mathbf{S}) - \boldsymbol{\Gamma}$, expanding the product derivatives and using the symmetry of $\mathbf{S}$ yields the identity
\begin{equation}
\mathbf{S}:\nabla\left[\nabla\cdot(2\nu_t\mathbf{S})\right]
= 2\nabla\cdot(\mathbf{S}^2\nabla\nu_t)
+ 2\left[\mathbf{S}:\nabla(\nabla\cdot\mathbf{S})\right]\nu_t,
\label{eq:force-product-expansion}
\end{equation}
which directly produces the conservative diffusion-reaction equation in Eq.~\eqref{eq:force-diffusion}. Because $\mathbf{S}$ is real and symmetric, $\mathbf{S}^2$ is positive semidefinite.

On boundaries with unconstrained variations of $\nu_t$, expanding the natural condition $\mathbf{n}\cdot(\mathbf{S}\mathbf{r}_F) = 0$ from Eq.~\eqref{eq:force-variation} gives the conservative boundary form
\begin{equation}
\mathbf{n}\cdot(\mathbf{S}^2\nabla\nu_t)
+ \nu_t\,\mathbf{n}\cdot\left[\mathbf{S}(\nabla\cdot\mathbf{S})\right]
= \frac{1}{2}\mathbf{n}\cdot(\mathbf{S}\boldsymbol{\Gamma}).
\label{eq:force-conservative-natural-bc}
\end{equation}
For the regularized tensor objective in Eq.~\eqref{eq:tensor-regularized-functional}, integration by parts of the spatial gradient term analogously yields the natural condition $D_T\,\mathbf{n}\cdot\nabla\nu_t = 0$ on unconstrained boundaries.

\subsection{Curl expansion and hyperbolic principal part}
\label{app:curl-principal}
With the symmetric tensor $(K_k)_{ij} = \epsilon_{kim}S_{mj} + \epsilon_{kjm}S_{mi}$ defined in Eq.~\eqref{eq:curl-K-definition}, symmetry and interchange of derivative indices allow each component of the curl residual in Eq.~\eqref{eq:curl-3d-residual} to be expanded as
\begin{equation}
\begin{aligned}
(r_C)_k
&= \partial_i\partial_j\left[\nu_t (K_k)_{ij}\right] - (\nabla\times\boldsymbol{\Gamma})_k\\
&= (K_k)_{ij}\partial_i\partial_j\nu_t
+ 2\left[\partial_i(K_k)_{ij}\right]\partial_j\nu_t\\
&\quad+ \left[\partial_i\partial_j(K_k)_{ij}\right]\nu_t
- (\nabla\times\boldsymbol{\Gamma})_k, \qquad k = 1, 2, 3,
\end{aligned}
\label{eq:curl-component-expansion}
\end{equation}
which rearranges into the conservative flux form in Eq.~\eqref{eq:curl-general-flux}. Because $\mathbf{S}$ is symmetric, $\operatorname{tr}(\mathbf{K}_k) = 2\epsilon_{kim}S_{mi} = 0$, so each nonzero $\mathbf{K}_k$ has eigenvalues of opposite signs.

In the special case of a planar incompressible mean flow, only the out-of-plane curl component remains, and the in-plane coefficient matrix reduces to
\begin{equation}
\begin{gathered}
\mathbf{K} = 2\begin{pmatrix} S_{12} & -S_{11} \\ -S_{11} & -S_{12} \end{pmatrix},
\qquad \det\mathbf{K} = -4(S_{11}^2 + S_{12}^2),\\
\lambda_\pm(\mathbf K) = \pm 2\sqrt{S_{11}^2 + S_{12}^2}.
\end{gathered}
\label{eq:curl-planar-matrix}
\end{equation}
The opposite-sign eigenvalues directly manifest the hyperbolic principal structure of the curl-matching operator wherever $\mathbf{S} \ne \mathbf{0}$.

\subsection{Numerical solution}
\label{app:numerical-solution}
Reference flow fields are mapped onto the finite-volume mesh, and the discrete inverse equations are solved at fixed reference strain. In the regularized tensor inversions, a uniform spatial coupling coefficient $D_T$ is used in Eq.~\eqref{eq:tensor-diffusion-reaction}. In the forward mean-flow recovery calculations, to avoid anti-diffusive numerical instability where the effective viscosity becomes negative ($\nu + \nu_t < 0$), the non-negative part of $\nu_t$ is treated implicitly within the viscous operator while the negative part is handled explicitly as a source contribution \citep{Zang1993DynamicMixed,Pickering2021OptimalViscosity}. The discrete coupled pressure-velocity equations are solved using a Jacobian-free Newton-Krylov method under the prescribed bulk-velocity constraint.

\section{Parameterized construction and its recovery restriction}
\label{app:construction-definitions}
All fields in this construction are periodic on $\mathcal D=[-\pi,\pi)^2$, with inner products and norms defined as domain averages (e.g., $\langle\mathbf a,\mathbf b\rangle_{\mathcal D}=|\mathcal D|^{-1}\int_{\mathcal D}\mathbf a\cdot\mathbf b\,\mathrm dV$). The stress tensors are symmetric, trace-free, and independent of the third coordinate, so the forcing curl has only an out-of-plane component, $\boldsymbol\Omega=\Omega\mathbf e_z$. Because each test case is evaluated at a fixed control level $\gamma\ge0$, explicit $\gamma$-subscripts on the reference and stress fields are suppressed below unless needed for clarity.

\subsection{Reference balance and filtered components}
\label{app:v9-reference-family}
To specify an explicit representation space on the periodic domain, we define $\nu_t$ within the finite-dimensional periodic function space
\begin{equation}
\mathcal V=\left\{\sum_{|k_x|,|k_y|\le2}\widehat v_{\mathbf k}
e^{\mathrm i\mathbf k\cdot\mathbf x}:\ \widehat v_{-\mathbf k}=\overline{\widehat v_{\mathbf k}}\right\},
\qquad\dim\mathcal V=25.
\label{eq:v7-background}
\end{equation}
The reference velocity $\mathbf U_{\mathrm{ref}}$ has zero domain mean and is generated by a periodic streamfunction with modes $|k_x|,|k_y|\le3$. Throughout the construction, the molecular viscosity is $\nu=1/20$ and the external driving is held fixed at
\begin{equation}
\mathbf f_0=\bigl((1+\nu)\sin y+\tfrac18\sin2y,
-(1+\nu)\sin x-\tfrac18\sin2x\bigr)^{\mathsf T}.
\label{eq:v9-fixed-drive}
\end{equation}
At $\gamma=0$, the unattainable component vanishes ($\gamma\mathbf R=\mathbf0$), and the reference flow is prescribed directly as $\mathbf U_{\mathrm{ref}}=(\sin y,-\sin x)^{\mathsf T}$ with background viscosity $\nu_b=1+(\cos x+\cos y)/8$. For $\gamma>0$, the reference state $(\mathbf U_{\mathrm{ref}},p_{\mathrm{ref}})$ and background viscosity $\nu_b\in\mathcal V$ satisfy the rebalanced momentum equation
\begin{equation}
\begin{gathered}
(\mathbf U_{\mathrm{ref}}\cdot\nabla)\mathbf U_{\mathrm{ref}}+\nabla p_{\mathrm{ref}}
=\nabla\cdot[2(\nu+\nu_b)\mathbf S_{\mathrm{ref}}]+\gamma\boldsymbol\Gamma_R+\mathbf f_0,\\
\nabla\cdot\mathbf U_{\mathrm{ref}}=0,
\end{gathered}
\label{eq:v9-fixed-drive-balance}
\end{equation}
where $\mathbf S_{\mathrm{ref}}=\operatorname{sym}\nabla\mathbf U_{\mathrm{ref}}$. The unit-amplitude unattainable forcing $\boldsymbol\Gamma_R=\nabla\cdot\mathbf R$ is divergence-free ($\nabla\cdot\boldsymbol\Gamma_R=0$) and thus orthogonal to all periodic pressure gradients, with its curl normalized to $\|\Omega_R\|^2=c_C=5/(8\pi^2)$. Its unattainability is enforced by the orthogonality conditions stated in Appendix~\ref{app:v7-orthogonality}.

The non-driving stress additions $\mathbf Q$ and $\mathbf H$ are generated from a scalar potential $\Psi$:
\begin{equation}
\Psi=\frac a4(\cos x\cos2y-\cos2x\cos y)
-\frac b{24}(\cos x\cos3y-\cos3x\cos y),
\label{eq:app-filtered-potentials}
\end{equation}
where $a=\frac12(\sqrt{1+4\gamma}+1)$ and $b=a-1$. Setting $\phi=\frac12\Delta\Psi$, the stress components are given by
\begin{equation}
\begin{gathered}
H_{xx}=-H_{yy}=\tfrac12(\Psi_{xx}-\Psi_{yy}),\qquad
H_{xy}=H_{yx}=\Psi_{xy},\\
H_{zz}=0,\qquad\mathbf Q=\mathbf H-\phi\,\operatorname{diag}(1,1,-2).
\end{gathered}
\label{eq:app-filtered-stresses}
\end{equation}
By construction, $\nabla\cdot\mathbf Q=\mathbf0$ and $\nabla\cdot\mathbf H=\nabla\phi$, so adding $\alpha\mathbf Q+\beta\mathbf H$ shifts the reference pressure to $p_{\mathrm{ref}}+\beta\phi$ without altering $\mathbf U_{\mathrm{ref}}$ or $\mathbf f_0$. For forward mean-flow recovery, each inverse eddy-viscosity field $\nu_t$ is held fixed in
\begin{equation}
\begin{gathered}
(\mathbf U\cdot\nabla)\mathbf U+\nabla p
=\nabla\cdot[2(\nu+\nu_t)\mathbf S(\mathbf U)]+\mathbf f_0,\\
\nabla\cdot\mathbf U=0,\qquad\langle\mathbf U\rangle_{\mathcal D}=\mathbf0.
\end{gathered}
\label{eq:v7-forward}
\end{equation}

\subsection{Eddy-viscosity selection and the irreducible curl error}
\label{app:v7-orthogonality}
At the fixed reference strain $\mathbf S_{\mathrm{ref}}$, define the linear matching operators on $\mathcal V$ as
\begin{equation}
\begin{gathered}
A_Tv=2v\mathbf S_{\mathrm{ref}},\qquad
A_Fv=\nabla\cdot(2v\mathbf S_{\mathrm{ref}}),\\
A_Cv=\bigl(\nabla\times\nabla\cdot(2v\mathbf S_{\mathrm{ref}})\bigr)_z,
\qquad v\in\mathcal V.
\end{gathered}
\label{eq:app-matching-operators}
\end{equation}
The unattainable component is constructed to be orthogonal to the range of each operator on $\mathcal V$:
\begin{equation}
\begin{gathered}
\langle A_Tv,\mathbf R\rangle_{\mathcal D}=0,\qquad
\langle A_Fv,\boldsymbol\Gamma_R\rangle_{\mathcal D}=0,\\
\langle A_Cv,\Omega_R\rangle_{\mathcal D}=0,\qquad\forall v\in\mathcal V.
\end{gathered}
\label{eq:app-common-orthogonality}
\end{equation}
Because these cross terms vanish, each matching objective at $\alpha=\beta=0$ separates cleanly for any perturbation $\delta\nu\in\mathcal V$:
\begin{equation}
J_X(\nu_b+\delta\nu)=J_X(\nu_b)+\frac{|\mathcal D|}{2}\|A_X\delta\nu\|^2,
\qquad X\in\{T,F,C\}.
\label{eq:app-common-minimum}
\end{equation}
All three operators have full column rank on $\mathcal V$, so every inversion uniquely returns $\nu_b$ at $\alpha=\beta=0$. When $\alpha$ and $\beta$ are nonzero, linearity directly yields Eq.~\eqref{eq:v9-selected-coefficients}, with
\begin{equation}
\nu_{Q,T}=\alpha A_T^\dagger\mathbf Q,\qquad
\nu_{H,T}=\beta A_T^\dagger\mathbf H,\qquad
\nu_{H,F}=\beta A_F^\dagger\nabla\phi,
\label{eq:app-selected-contributions}
\end{equation}
where $A_X^\dagger$ denotes the least-squares inverse of $A_X$ on $\mathcal V$. At $\gamma=0$, these contributions reduce explicitly to $\nu_{Q,T}=\alpha\sin x\sin y$ and $\nu_{H,T}=\nu_{H,F}=\beta\sin x\sin y$. Meanwhile, regardless of $\alpha$ and $\beta$, the curl objective retains the irreducible lower bound
\begin{equation}
\min_{\nu_t\in\mathcal V}\|A_C\nu_t-\Omega\|^2
=\gamma^2\|\Omega_R\|^2=\frac{5\gamma^2}{8\pi^2}.
\label{eq:app-clean-curl-floor}
\end{equation}
For all displayed control levels, the reference balances and orthogonality conditions are satisfied to numerical precision.

\subsection{Lower bound on the velocity-recovery error}
\label{app:v7-response}
For $\gamma>0$, any eddy viscosity $\nu_t\in\mathcal V$ selected in the comparisons incurs a strictly positive velocity-recovery error,
\begin{equation}
E_U\ge E_{U,\min}(\gamma)>0,
\label{eq:v7-response-inequality}
\end{equation}
where the lower bound $E_{U,\min}(\gamma)$ follows from a weak-form energy estimate on the velocity error $\mathbf e=\mathbf U-\mathbf U_{\mathrm{ref}}$ (with $z=\|\mathbf e\|$ and $E_U=100z/\|\mathbf U_{\mathrm{ref}}\|$).

Specifically, take the smooth, divergence-free unattainable force $\mathbf w=\gamma\boldsymbol\Gamma_R$ as a test field and denote the forcing residual by $\mathbf r_{\nu_t}=\nabla\cdot(2\nu_t\mathbf S_{\mathrm{ref}})-\boldsymbol\Gamma$. By the orthogonality condition~\eqref{eq:app-common-orthogonality} and the divergence-free property of $\mathbf w$, testing $\mathbf r_{\nu_t}$ against $\mathbf w$ isolates the unattainable forcing norm:
\begin{equation}
\langle\mathbf w,\mathbf r_{\nu_t}\rangle_{\mathcal D}=-\|\mathbf w\|^2=:-d_\gamma<0.
\label{eq:app-tested-forcing}
\end{equation}
On the other hand, subtracting the reference balance~\eqref{eq:v9-fixed-drive-balance} from the recovery equation~\eqref{eq:v7-forward}, testing with $\mathbf w$ to eliminate the pressure gradient, and integrating by parts gives
\begin{equation}
\langle\mathbf w,\mathbf r_{\nu_t}\rangle_{\mathcal D}
=\langle\mathbf g_{\nu_t},\mathbf e\rangle_{\mathcal D}
-\langle\mathbf e,\mathbf S(\mathbf w)\mathbf e\rangle_{\mathcal D},
\label{eq:app-momentum-error-balance}
\end{equation}
where $\mathbf g_{\nu_t}=-(\mathbf U_{\mathrm{ref}}\cdot\nabla)\mathbf w+(\nabla\mathbf U_{\mathrm{ref}})^{\mathsf T}\mathbf w-\nabla\cdot[2(\nu+\nu_t)\mathbf S(\mathbf w)]$. Bounding the two terms on the right-hand side with $M_\gamma=\|\mathbf S(\mathbf w)\|_{\mathrm{op},\infty}$ and $C_\gamma=\max_{\nu_t}\|\mathbf g_{\nu_t}\|$ (taken over the compared inversions) yields the quadratic inequality $d_\gamma\le C_\gamma z+M_\gamma z^2$. Solving for $z$ directly specifies the explicit bound in Eq.~\eqref{eq:v7-response-inequality}:
\begin{equation}
E_{U,\min}(\gamma)=\frac{100}{\|\mathbf U_{\mathrm{ref}}\|}
\frac{2d_\gamma}{C_\gamma+\sqrt{C_\gamma^2+4M_\gamma d_\gamma}}.
\label{eq:app-explicit-velocity-bound}
\end{equation}
In particular, at $\alpha=\beta=0$, all three inversions return $\nu_b$ and therefore share the same nonzero velocity error.

\section{Reference conventions and quantitative measures}
\label{app:quantitative-measures}
\label{app:numerical-realization}
\label{app:hill-geometry-statistics}
\label{app:hill-driving-response}
Use \(w_i=V_i/\sum_jV_j\) and \(\|a\|_V^2=\sum_iw_i|a_i|^2\). Stress and pressure retain a consistent isotropic convention: \(\boldsymbol\tau\mapsto\boldsymbol\tau+\pi\mathbf I\), \(p\mapsto p+\pi\) and \(\boldsymbol\Gamma\mapsto\boldsymbol\Gamma+\nabla\pi\) leave \(-\nabla p+\boldsymbol\Gamma\) unchanged.

\paragraph{Recovery and reversed-flow geometry.}
For the reference belonging to each comparison, \(E_U\) is given by Eq.~\eqref{eq:velocity-recovery-error}, with the norms evaluated using the same volume weights. The pressure error is
\begin{equation}
\begin{gathered}
E_p=100\frac{\|\widetilde p-\widetilde p_{\mathrm{ref}}\|_V}{P_0},\\
\widetilde p=p-\langle p\rangle_V,\qquad
\widetilde p_{\mathrm{ref}}=p_{\mathrm{ref}}-\langle p_{\mathrm{ref}}\rangle_V.
\end{gathered}
\end{equation}
In the batch comparisons, \(P_0\) is the fixed original DNS pressure scale. Each geometry receives equal weight in the mean and standard deviation.

For \(A_j=\{\mathbf x:U_{x,j}<0\}\), with \(D\) denoting DNS, define
\begin{equation}
\mathrm{IoU}=\frac{|A_j\cap A_D|}{|A_j\cup A_D|},\qquad
d_A=\frac{|A_j\triangle A_D|_{\rm area}}{L_D},
\end{equation}
where \(L_D\) is the total length of the internal DNS zero-velocity boundary, including all components. The equivalent displacement expresses the full-region area difference on the DNS boundary-length scale.

\paragraph{Matching and driving measures.}
With \(A_F\nu_t=\nabla\cdot(2\nu_t\mathbf S_{\mathrm{ref}})\), the physical matching residuals are
\begin{equation}
\begin{gathered}
\mathbf r_F=A_F\nu_t-\boldsymbol\Gamma_{\mathrm{ref}},
\qquad r_C=(\nabla\times\mathbf r_F)_z,\\
E_F=100\frac{\|\mathbf r_F\|_V}{\|\boldsymbol\Gamma_{\mathrm{ref}}\|_V},\qquad
E_C=100\frac{\|r_C\|_V}{\|(\nabla\times\boldsymbol\Gamma_{\mathrm{ref}})_z\|_V}.
\end{gathered}
\end{equation}
For fixed-bulk driving comparisons, \(P\) projects onto the volume-orthogonal complement of the pressure-gradient and uniform streamwise-force space. Writing \(\mathbf d=P\boldsymbol\Gamma\) and \(\mathbf r=\mathbf d-PA_F\nu_t\) for the selected eddy viscosity, the plotted squared-norm ratios for the common forcing and the unrepresented driving left by each inversion are
\begin{equation}
100\frac{\|\mathbf d\|_V^2}{\|\boldsymbol\Gamma\|_V^2},\qquad
100\frac{\|\mathbf r\|_V^2}{\|\boldsymbol\Gamma\|_V^2},\qquad
100\frac{\|\mathbf r\|_V^2}{\|\mathbf d\|_V^2}.
\label{eq:hill-unrepresented-share}
\end{equation}
In the controlled amplification test (Sec.~\ref{sec:hill-driving-limits}), the forcing increment $\boldsymbol\Gamma_\Delta$ is extracted as a fixed smooth field from the baseline unrepresented driving.

\paragraph{Local eddy-viscosity responses.}
The weak-region statistics use windows extracted from the full-domain inverse eddy-viscosity fields. For a window $\mathcal W$, the volume-weighted mean and normalized fluctuation RMS are
\begin{equation}
\overline{\nu_t}_{\mathcal W}=\frac{\sum_{i\in\mathcal W}V_i\nu_{t,i}}{\sum_{i\in\mathcal W}V_i},\qquad
\mathrm{RMS}=\frac1\nu\left[\frac{\sum_{i\in\mathcal W}V_i(\nu_{t,i}-\overline{\nu_t}_{\mathcal W})^{2}}{\sum_{i\in\mathcal W}V_i}\right]^{1/2}.
\label{eq:hill-window-coefficient-rms}
\end{equation}
The local maps and their fluctuation RMS use $\nu_t-\overline{\nu_t}_{\mathcal W}$. The database statistics use the same fluctuation RMS, with equal weights for the 87 weak-strain windows across the 29 geometries. Summary bars show the mean and standard deviation.

\clearpage
\bibliographystyle{unsrtnat}
\begingroup\small\raggedright
\bibliography{bibliography/references-signed-compact-v1,bibliography/section5-references-v1,bibliography/references-additions-20261202,bibliography/references-additions-20261203}
\endgroup
\end{document}